\documentclass[sigconf,nonacm]{acmart}

\usepackage{booktabs}
\usepackage{tabularx}
\usepackage{multirow}
\usepackage{longtable}
\usepackage{pgfplots}
\pgfplotsset{compat=1.18}
\usetikzlibrary{patterns}
\newcolumntype{Y}{>{\raggedright\arraybackslash}X}

\begin{document}

\title{Names Without Mandates}
\subtitle{Who Answers When Machines Act in Someone's Name, from AI Agents to Robots and Autonomous Vehicles}

\author{Hanjing Shi}
\affiliation{\institution{Lehigh University}\city{Bethlehem}\state{Pennsylvania}\country{USA}}
\email{hasa23@lehigh.edu}

\begin{abstract}
Machines now act in people's names. Software agents send messages and make purchases, household robots handle objects in homes, and driverless cars carry passengers on public roads. Each act raises three questions: who authorized it, who answers for it, and who can contest it. Industry and government are answering with identity infrastructure that gives each machine a verifiable name. We separate four elements that accountability requires: the \emph{name} that identifies a machine and its holder; the \emph{mandate}, a record of what a principal authorized for one specific act; the \emph{record} of what happened and who holds it; and the \emph{dispute right} that lets a party compel a response about that act. We coded 135 openly readable documents dated 2022 to 2026 that govern three tiers of acting machines (55 for software agents, 40 for robots, and 40 for autonomous vehicles) with one eleven-dimension codebook. Every tier binds the machine to its operator. A specific act is bound to a principal's approval in 26 documents, mostly written by industry. Records follow claims: industry binds the act where a party holds a claim that needs the record, as card chargebacks do for payment agents (odds ratio 4.0 stratified by tier, $p = .028$), while public law opens routes to complain, appeal, or sue and leaves the act itself unrecorded. As physical stakes rise, public law writes a growing share of the documents (20\%, 50\%, and 75\% per tier), bringing gatekeepers (6.4 times the odds of industry documents) and routes for injured third parties (5.5 times) and naming operators in place of the person who instructed the machine. The model behind a software agent is recorded in none of 44 industry documents, and the control mode at the moment of an act (autonomous, owner-directed, or remotely operated) in 10 of 135. Of 80 robot and vehicle documents, 42 name no party that answers for harm; private terms place harm on the user in 9 of the 10 that do, and public law places it on businesses, manufacturers, and insurers in 21 of 27. We propose mandates that record the principal, the models, and the control mode of each consequential act, obligations to attach to names, and an experiment on how people read them.
\end{abstract}



\maketitle

%=====================================================================
\section{Introduction}
%=====================================================================

When a machine acts for someone, every act raises three questions: who authorized it, who answers for it, and who can contest it. Three cases from 2026 put each question in concrete form. A dating platform's AI assistant converses privately with each user and then describes one user to another \cite{perez2026bee}; every introduction passes one person's confidences to a second person, and the authority over that disclosure belongs to the person described, who is absent from the exchange. A carmaker began selling a driverless car to private owners under an agreement in which the owner buys the insurance, the manufacturer's software does the driving, and the manufacturer may take remote control; the reported terms leave the division of liability after a crash open \cite{axios2026cybercab,electrek2026cybercab}. A robotaxi operator filed federal crash reports with every narrative redacted as confidential business information; once unredacted, the reports showed that remote teleoperators had been driving in two of seventeen crashes \cite{techcrunch2026teleop,electrek2026unredact}. In each case a stable name identified a machine and its holder. Each answer depended on a fact outside the name: whose consent governed a disclosure, who was in control when the car moved, and who held the record that would show it.

Industry and government are now building infrastructure to answer these questions. In November 2026 the Agent Name Service (ANS), an open standard that anchors each software agent to an internet domain and records its registration in an append-only public log, became a Linux Foundation project, presented as a way for organizations to know who an agent represents before trusting it to act \cite{lf2026ans}. Domain registrars issue such names for free \cite{porkbunguide}; content delivery networks, which carry much of the web's traffic, verify signed agent requests and keep allowlists \cite{cfverified}; and a payment protocol backed by more than sixty organizations requires the user to sign a record of each purchase the agent makes \cite{parikh2025ap2,ap2spec}. NIST's National Cybersecurity Center of Excellence has opened a project to apply identity and authorization standards to AI agents \cite{nist2026nccoe}. Machines with bodies receive names of their own: drones broadcast identification throughout each flight, in the European Union including the operator's registration number \cite{faa2021remoteid,eudrone945}, sidewalk delivery robots carry a marker with a unique number and the operator's contact \cite{flpdd}, and driverless cars operate under state authorizations whose holders receive the citations \cite{texas2025sb2807}.

To examine what this infrastructure accomplishes, we separate four elements that the word \emph{identity} tends to merge. The \emph{name} identifies a machine and the party that holds it, the \emph{name holder}, who is usually its \emph{operator}, the party that runs it. The \emph{mandate} records what a \emph{principal}, the person or organization the machine acts for, authorized for one specific act. The \emph{record} is the evidence of what the machine did, and it matters who holds it. The \emph{dispute right} is a formal route through which a party can compel a response about a specific act, such as a credit-card chargeback, a correction request, an insurance claim, or a regulator's demand. We say that a document \emph{binds} an element when it records that element in verifiable form and attaches it to the machine or its act. A name answers who holds the machine; the mandate, the record, and the dispute right answer the three questions above.

Research and law have concentrated on the name. Governance proposals call for agent identifiers \cite{chan2024visibility,chan2024ids}, authenticated delegation \cite{south2025position}, infrastructure for inclusivity, visibility, and liability \cite{kolt2026governing}, and privacy-preserving agent IDs issued by directories that verify principals \cite{khoja2026aaf}. Empirical work catalogues deployed agent products and their safety documentation \cite{casper2025index,staufer2026index}, and technical surveys compare protocols and registries \cite{ehtesham2025survey,singh2025registry}. Law attributes an electronic agent's records to the person whose act it was \cite{ueta1999}, requires bots to disclose that they are bots \cite{sb1001,euaiact}, and assigns provider duties to whoever puts a name on a high-risk system \cite{euaiact}. The most recent proposals name the limit of this route: the Accountable Agents Framework states that attribution is necessary but insufficient for accountability \cite{khoja2026aaf}, and legal scholars separate tying an action to a human principal from individuating the agent that took it \cite{arbel2026count}. Robot ethics and vehicle law debate liability for physical machines in their own terms \cite{winfield2017ebb,abraham2019av,perlo2025embodied}. These literatures share a question and lack a common instrument: what the documents now governing acting machines record about an act, for whom, and how that allocation shifts when machines act through bodies on bystanders outside any agreement. The stakes are concrete. Accountability, contestation, and credit are assigned per act and per affected person \cite{cooper2022accountability,lyons2021contestability,porsdammann2023credit}, and agents increasingly compose several models per request \cite{ong2025routellm,wang2025moa}. If the infrastructure binds only the name, the three questions will be answered at scale by whoever holds it, and the policy now being built on that infrastructure inherits the omission.

We therefore ask:
\textbf{RQ1}: What do the documents governing machines that act for people bind, and at which stage of an act?
\textbf{RQ2}: Why does binding differ across families of documents and tiers of machines?
\textbf{RQ3}: What remains unbound: the model and the control mode behind an act, the succession of control, and the people an act reaches?
\textbf{RQ4}: As physical stakes rise from software agents to robots to autonomous vehicles, how do the documents reallocate who is named, who approves, and who answers?

To answer them, we coded 135 openly readable documents dated 2022 to 2026 in three tiers: 55 for software agents, 40 for robots, and 40 for autonomous vehicles. Each tier has families of about ten that run from the parties who build and deploy machines to the public law that governs them. One codebook of eleven dimensions follows an act from identity to challenge, and every code carries a verbatim anchor. We tested tier differences and the central regularity with permutation tests stratified by tier and by source type, Bayesian estimates, simulated coding error, and a fragility index. We then traced four acts through the coded components, each anchored in a documented case.

The answers form a single picture. For RQ1, every tier binds the machine to its operator, and an operator-only tie is the most common per-act code in each tier (68 of 135 documents). A specific act is bound to a principal's approval in 26 documents, through payment mandates, bookings, flight rules, and supervised sessions, most of them written by industry. For RQ2, industry binds the act where some party holds a claim that needs the record (odds ratio 4.0 stratified by tier): the cardholder's chargeback in payments and the operator's fees and indemnities in bookings. Public law opens routes for claims, and the act stays unrecorded for the person who complains; where a regulator holds the claim, as for vehicles, records of software and control mode go to the regulator. For RQ3, the model behind a software agent is recorded in none of 44 industry documents, the control mode at the moment of an act in 10 of 135, and laws that assign liability for AI name who answers while recording no act. For RQ4, public law writes 20\%, 50\%, and 75\% of the documents per tier; it brings gatekeepers and routes for injured people and names operators in place of the person who instructed the machine, and 42 of 80 robot and vehicle documents name no party that answers for harm.

This paper makes four contributions:
\begin{enumerate}
\item \textbf{A framework that separates name, mandate, record, and dispute right.} Prior work on agent identity treats identification as the route to accountability \cite{chan2024ids,khoja2026aaf}, and work on robots and vehicles treats liability allocation \cite{abraham2019av,ukav2024}. The four elements give both one vocabulary and make the distance between a name and an answerable act measurable for any machine that acts in someone's name.
\item \textbf{The first cross-tier audit with one instrument.} Prior work compares these machines conceptually: a taxonomy sorts robots and AI agents into tiers for proportional governance \cite{ning2026tools}, an autonomy scale for AI agents borrows from vehicle law \cite{smakman2024autonomy}, and regulatory mappings cover one jurisdiction for one kind of machine \cite{nannini2026eulaw,perlo2025embodied}. To our knowledge, this is the first study to code the documents that govern software agents, robots, and autonomous vehicles with the same codebook. It makes the governing documents themselves the object of an accountability audit, extending empirical work that catalogues agent products \cite{casper2025index,staufer2026index} or compares single protocols \cite{ehtesham2025survey,singh2025registry}, and grounding the frameworks now proposed for agent identity \cite{south2025position,khoja2026aaf} in what deployed documents commit to. The released dataset, dating rule, and anchors support repeated audits as these documents evolve.
\item \textbf{Two regularities and their tests.} Records follow claims: industry records a specific act where a party holds a claim that needs the record, and that party decides whom the record serves, while public law grants routes to complain before it requires the evidence a complaint needs. Public law takes over the record as stakes rise: documents for machines that can injure bystanders are written increasingly by regulators, who bring gatekeepers and routes for injured people and name operators in place of the person who instructed the machine. Together they turn contestability, which prior work treats as a property of decisions a system makes about a person \cite{hirsch2017contestability,lyons2021contestability,alfrink2023contestable}, into a design lever for infrastructure: a dispute right that places the burden of proving authorization on the party holding the records is what induces documents to record the acts done in a principal's name.
\item \textbf{Designs that travel across tiers, and a test.} Mandates that record the principal, the models invoked, and the control mode of each consequential act, derived from deployed payment primitives; five obligations regulators can attach to a machine's name; and a preregistrable experiment on how people read verified names, provenance disclosures, and succession labels.
\end{enumerate}

%=====================================================================
\section{Related Work}
%=====================================================================

\subsection{Proposals, catalogues, and surveys of agent identity}

Chan et al.\ define visibility as information about where, why, how, and by whom AI agents are used, and examine agent identifiers, real-time monitoring, and activity logs as measures to obtain it \cite{chan2024visibility}. Their proposal for IDs attaches identifiers to system instances so that a party knows whom to investigate or contact after an incident \cite{chan2024ids}, and later work places identifiers within a broader agenda of agent infrastructure \cite{chan2025infrastructure}. South et al.\ extend OAuth 2.0 and OpenID Connect so that services can verify which human delegated which permissions to which agent \cite{south2025position}. Kolt applies agency law and principal--agent theory to AI agents and calls for technical and legal infrastructure that supports inclusivity, visibility, and liability \cite{kolt2026governing}. NIST's concept paper asks how existing identity and authorization standards should extend to agents \cite{nist2026nccoe}. Characterizations of agents by autonomy, efficacy, goal complexity, and generality \cite{kasirzadeh2025characterizing}, and earlier work on harms from increasingly agentic systems \cite{chan2023harms}, motivate these proposals.

The latest proposals move from identification toward accountability. The Accountable Agents Framework has directories verify principals and issue privacy-preserving IDs, with the principal's verified identity recoverable only through a process the directory publishes; it identifies an agent only by how it authenticates, so that a change of model or context leaves the agent's identity unchanged, lets directories store the model among optional fields, and leaves the assignment of liability open \cite{khoja2026aaf}. Arbel, Goldstein, and Salib distinguish thin identity, which ties every AI action to a human principal, from thick identity, which individuates agents as actors \cite{arbel2026count}. A national agent-identity layer in China binds each agent to a verified legal principal through knowledge split between two agencies, on the thesis that only attribution carries legal force \cite{he2026split}. Surveys of the field name recursive delegation \cite{otsuka2026identity} and auditability \cite{nian2026auditable} as open problems. These works design what identity infrastructure should do; our audit supplies evidence about what deployed standards commit to record and an explanation for the pattern.

Two empirical lines document what exists. The AI Agent Index catalogues deployed agentic products from public information, recording components, application domains, and safety practices, and finds ample information on capabilities and limited information on safety \cite{casper2025index}; its 2025 edition documents 30 widely used agents in greater depth \cite{staufer2026index}. Protocol and registry surveys compare MCP, A2A, and related protocols \cite{ehtesham2025survey} and registry architectures \cite{singh2025registry} on discovery, identity validation, security, and interoperability. The Index studies agent products; the surveys study one protocol layer at a time for engineering fitness. We study the governing documents across layers and across tiers of machines, asking what each commits to record about an act and for whom.

\subsection{Auditing protocols and documentation as governance}

Public documents can serve as evidence of how a technical ecosystem allocates responsibility. Longpre et al.\ audited the robots.txt files and terms of service of 14{,}000 web domains over time and showed that a protocol designed before AI could not express how creators want their content used for AI \cite{longpre2024consent}. Accountability frameworks reconstruct decisions end to end from such records \cite{raji2020closing}, and an audit of agent harnesses, the software frameworks that run agents and call their tools, traced one delegated action through permission, execution, evidence, intervention, repair, and challenge, finding that documentation covers the early stages far more often than the later ones \cite{anon2026a}. We follow these designs: a defined corpus of public documents, a structured codebook, verbatim anchors, and a lens that follows an action from authorization to challenge.

\subsection{Electronic agents in law}

Existing law already answers parts of the attribution question. The Uniform Electronic Transactions Act attributes an electronic record to a person if it was that person's act and allows contracts to form through the interaction of electronic agents even when no individual reviewed the agents' actions \cite{ueta1999}; UNCITRAL's 2024 Model Law extends this approach to automated contracting \cite{uncitral2024}. California requires bots used to influence purchases or votes to disclose that they are bots \cite{sb1001}, and the EU AI Act requires that people be informed when they interact with an AI system and makes whoever places its name on a high-risk system its provider \cite{euaiact}. Consumer credit law allocates loss for unauthorized and disputed charges \cite{fcba,tila1643}. Ayres and Balkin argue that because AI agents lack intentions, law should hold the people who deploy them to objective standards of care \cite{ayres2024risky}. Riedl and Desai show that computer-science models of agents under-theorize two pillars of agency law, loyalty to the principal and the third parties an agent deals with \cite{riedl2025law}, and fiduciary design asks an AI system to identify its principals and serve their interests \cite{benthall2023fiduciary}. The EU's revised Product Liability Directive treats software and AI systems as products, lets courts order a defendant to disclose evidence, and presumes defectiveness when the defendant fails to \cite{pld2024}. Practitioners observe that these frameworks recognize agent-formed contracts while leaving open when a generative agent's unexpected conduct binds the person who deployed it \cite{quinn2026agents}. Our audit shows which of these legal hooks the emerging documents supply evidence for.

\subsection{Accountability, mediation, and credit}

Accountability research treats responsibility as relational and distributed \cite{cooper2022accountability} and recalls the problem of many hands, in which outcomes arise from many contributors and responsibility attaches to none \cite{thompson1980hands}; responsibility gaps open in culpability, moral and public accountability, and active responsibility, and learning systems widen gaps that sociotechnical complexity already creates \cite{santonidesio2021gaps}. Contestability requires that affected people can see, question, and change decisions \cite{lyons2021contestability}. Design research built contestability into clinical machine-learning tools \cite{hirsch2017contestability} and into a framework of contestable AI spanning explanation, human review, and appeal \cite{alfrink2023contestable}, and the GDPR gives people a right to contest decisions based solely on automated processing \cite{gdpr}. This work concerns decisions a system makes about a person. Agents add acts done and statements made in a person's name, which open a second contest: the principal disputing that an act was theirs, alongside the affected party disputing what the act did to them. In AI-mediated communication, agents modify, augment, or generate messages on a communicator's behalf \cite{hancock2020aimc}; perceived AI authorship lowers judged trustworthiness \cite{jakesch2019aimc}, and responsibility for failed mediated messages shifts toward the AI \cite{hohenstein2020crumple} or the nearest human \cite{elish2019crumple}. Credit follows its own logic: the more people anthropomorphize an AI, the more credit and responsibility they assign to it, reshaping what the humans involved receive \cite{epstein2020credit}; users declare authorship of AI-generated text they feel little ownership over \cite{draxler2024ghostwriter}, and generative AI earns users less credit for good outputs while leaving them blameworthy for harmful ones \cite{porsdammann2023credit}. A represented identity can lend weight to a generated judgment, a mechanism called borrowed authority \cite{anon2026b}, while a verification badge on a news account left its judged credibility unchanged \cite{edgerly2019bluecheck}; what a verified name lends to a machine's message is therefore an open empirical question. Identity infrastructure decides in advance which name the credit and the blame will find.

\subsection{Supply chains and multi-model systems}

AI systems are assembled from models, data, and services supplied by different actors, and accountability disperses along these supply chains \cite{cobbe2023supply}; developers in modular stacks locate responsibility elsewhere in the chain \cite{widder2023dislocated}. Agents route requests among models by cost and quality \cite{ong2025routellm,chen2024frugalgpt}, aggregate several models' outputs \cite{wang2025moa}, and delegate to other agents \cite{hammond2025multiagent}. Model cards \cite{mitchell2019modelcards} and dataset provenance audits \cite{longpre2024provenance} document components, and the Foundation Model Transparency Index found that no major developer disclosed significant information about downstream impact, including how users can seek redress for harm \cite{bommasani2023fmti}. The model behind an interface can change silently: model equality testing found 11 of 31 commercial endpoints serving Llama models deviating from the reference weights \cite{gao2025equality}, and providers can evade output-based detection of substitution, which leads auditors toward hardware attestation \cite{cai2025substitution}. Agent identity standards name the composite.

\subsection{Afterlives and succession}

The digital afterlife industry turns the dead into commercial assets \cite{ohman2017afterlife}, and griefbot design raises questions of consent, dignity, and retirement \cite{hollanek2024griefbots}. Morris and Brubaker distinguish first- and third-party creation, speaking as or about the deceased, and static or evolving representations \cite{morris2025ghosts}. Hu and Fangting imagine a 2035 standard requiring every on-chain agent to have a human owner and a designated heir \cite{hu2026inheritance}. Identity standards answer the succession question through their rules for transferring a name.

\subsection{Robots and autonomous vehicles}

Robot ethics proposes an ethical black box, a flight-data recorder for robots that logs sensor readings, actuator commands, and control decisions so that accidents can be investigated \cite{winfield2017ebb}, and a draft open standard specifies one for social robots \cite{winfield2022ebbstandard}. Policy analyses of embodied AI find existing rules for industrial robots and vehicles insufficient and call for clarified liability frameworks \cite{perlo2025embodied}. For automated vehicles, Abraham and Rabin propose replacing tort with manufacturer enterprise responsibility, a no-fault compensation scheme modeled on workers' compensation \cite{abraham2019av}; experiments show that when both a human driver and an automated system err, people reduce the blame they assign to the machine \cite{awad2020blame}; and the moral crumple zone describes how responsibility for an automated system's failure lands on the nearest human operator \cite{elish2019crumple}. Work that spans the tiers remains conceptual. Ning and Ding classify robots and AI agents into three tiers by their cyber, physical, social, and cognitive integration and propose governance proportional to each \cite{ning2026tools}; Smakman et al.\ derive an autonomy scale for AI agents from the UK's vehicle law \cite{smakman2024autonomy}; and Nannini et al.\ map EU law onto AI agent providers \cite{nannini2026eulaw}. These works ask how liability for physical machines should be allocated. We code the documents that govern robots and vehicles with the same instrument we apply to software agents, asking what their identity, mandate, and record provisions supply to that allocation.

%=====================================================================
\section{Method}
%=====================================================================

\subsection{Data collection}

\paragraph{Unit and scope.} The unit of analysis is a public document that defines how a machine acting for a person is identified, admitted to a place or service, authorized, recorded, or held responsible. We collected documents for three tiers, distinguished by what the machine can do to people. \emph{Software agents} act through speech, data, and transactions. \emph{Robots} act on physical objects in homes and workplaces and move through sidewalks and airspace. \emph{Autonomous vehicles} carry passengers commercially through public space and can injure third parties.

\paragraph{Inclusion criteria.} A document entered the corpus when it met four conditions. (1) \emph{Relevance}: it states at least one rule about the name, the mandate, the record, or the dispute right of a machine that acts for a person, as defined in Section~1. (2) \emph{Primary source}: it is a specification, Internet-Draft, statute, regulation, regulator notice or guidance, court-supervised or regulator-filed document, model card, or the terms, privacy notice, or developer documentation of an operator or maker. Press releases and explanatory notes entered when the issuer itself published them and they state the issuer's commitments. (3) \emph{Open access}: its full text is readable without an account or purchase, so that every code can be checked against its source. (4) \emph{Time window}: the version we coded is dated between January 1, 2022 and December 15, 2026.

\paragraph{Dating rule.} Each document receives the date of the version we coded. For statutes and regulations, this is the date of the last amendment in force, read from the official history note or consolidated text; a law enacted in 2018 and last amended in 2024 carries 2024, and a law last amended before 2022 falls outside the window even when it remains in force. For web pages, it is the stated effective or last-updated date. For pages that state no date, it is the launch date of the service or project the page governs, when the page cannot predate that launch (for example, rider rules for a robotaxi service launched in June 2025), or the page's copyright year. A page with no datable version was excluded.

\paragraph{Search and sampling.} We sampled purposively, aiming for the documents that the deployed systems and the governing institutions actually rely on, and searched four kinds of sources: standards and project sites (the IETF Datatracker, protocol specifications, and developer documentation); operators' and makers' legal and help pages; official legal databases (the eCFR and Federal Register, EUR-Lex, legislation.gov.uk, state legislatures' code sites, the Korea Legislation Research Institute, and Chinese and Japanese government portals); and public trackers of state laws on automated vehicles and delivery robots. We seeded each family with the most widely deployed systems and the jurisdictions with commercial deployments, then followed references between documents until a family reached its quota. Within each tier, documents form four or five families of about ten, ordered from the parties that build and deploy machines toward the public law that governs them, so that the same contrasts can be read within and across tiers.

\paragraph{Families.} \emph{Software agents} (55 documents) span identity and naming (12), web access (10), authorization (10), payments (12), and law and policy (11). The first four families cover the ANS drafts and registrars \cite{ansv2,porkbunguide,courtney2025godaddy}, agent directories and Microsoft's agent identity platform \cite{agntcyid,entraagentid}, Web Bot Auth and Cloudflare's signed agents \cite{wbacharter,cfwba}, A2A, MCP, and OAuth extensions \cite{a2aspec,mcp2026,senarath2025obo,chen2026gap}, the OpenID Foundation's analysis of agent identity \cite{openidagentic}, and the AP2, Verifiable Intent, Visa, Mastercard, x402, and Agentic Commerce protocols \cite{ap2spec,fourez2026vi,visatapgh,mcagentpay,x402,stripeacp}. The law and policy family covers a NIST concept paper on agent identity \cite{nist2026nccoe}, the UNCITRAL Model Law on Automated Contracting \cite{uncitral2024}, Singapore's governance framework for agentic AI \cite{imdaagentic}, Korea's AI framework act \cite{koreaaibasic}, China's labeling measures for AI-generated content \cite{chinalabel}, and six U.S. state laws on AI defenses, companion chatbots, high-risk decisions, and chatbot disclosure \cite{caab316,casb243,nyart47,coloradoai,utahai,maineai}. \emph{Robots} (40) span makers (10): purchase terms, privacy notices, product pages, model cards, and use policies \cite{onexterms,onexneo,spottcs,nvidiagroot,starshipprivacy,irobotprivacy}; specifications (10): an ethical black box standard and robot foundation-model reports, datasets, and benchmarks \cite{winfield2022ebbstandard,gemini2025robotics,autort2024,droid2024,lerobotv3,asimovbench}; public space (10): drone and delivery-robot rules in the United States, the United Kingdom, China, and Japan \cite{faa108,faa48,ukcaa3172,chinadrone,wvpdd,wehopdd}; and regulation (10): EU product, data, cyber, machinery, and AI law, UK product-security law, Korea's robot act, and a Japanese guideline for remote-operated delivery robots \cite{eumachinery,pld2024,eucra,eudataact,euaiact,ukpsti,korearobots,aichiremote}. \emph{Autonomous vehicles} (40) span operators (10): rider terms, rules, privacy notices, and first-responder plans of four operators \cite{waymotos,waymoprivacy,teslarideshare}; U.S. federal (10): NHTSA crash reporting, exemptions, enforcement, and rulemaking \cite{nhtsasgo,nhtsacruise,zooxexempt}; U.S. state (10) \cite{texas2025sb2807,ca2024ab1777,kyhb7,alads,msfave}; and international (10) \cite{ukav2024,ukaps,eu2022adsta,unr171,unr185,afgbv,shenzhenicv,beijingav,npajapan}.

\paragraph{Screening for the time window.} A first collection of 120 documents (40 per tier) included 28 whose coded version predated 2022 or could not be dated: six statutes on personal delivery devices last amended between 2018 and 2021, three drone rules from 2019 to 2021, the European Parliament's 2017 robotics resolution, a 2020 ROS~2 design document, UN Regulations 156 and 157 in their 2021 texts, two NTSB records from 2019, three state vehicle statutes last amended between 2017 and 2021, the UK's 2018 vehicle insurance act, a 2021 German ministry summary, and eight undated developer and operator pages. Each was replaced by a document in the same family that met all four criteria, and the replacement was coded with the same codebook. A Beijing regulation first coded from a law firm's English summary was recoded from the official Chinese text. We then added the eleven-document law and policy family for software agents, which balances the source types across tiers, and four widely deployed software documents that the first collection missed (Microsoft Entra Agent ID, the OpenID Foundation analysis, x402, and Mastercard Agent Pay). The final corpus holds 135 documents dated 2022 (5), 2023 (10), 2024 (14), 2025 (54), and 2026 (52). Documents were retrieved on December 14 and 15, 2026. Three exclusions recur in the analysis: standards sold by standards bodies, such as ISO robot-safety standards; Tesla's Cybercab purchase agreement, which is known through press reports that quote it and anchors an action path in Section~\ref{sec:paths}; and the withdrawn EU AI Liability Directive proposal. Appendix~\ref{app:corpus} lists all 135 documents; the released table lists the 29 screened-out or replaced documents and the reason for each.

\subsection{Codebook}

The codebook follows one act from identity to challenge, adapting the action-path diagnostic of prior work \cite{anon2026a}, and applies unchanged to all three tiers. \textbf{D1} records the identifiers bound to the machine (domain, key, registration, serial number, permit, account). \textbf{D2} records whether the end user, owner, passenger, or customer is named as the principal. \textbf{D3} is the per-act tie, an ordinal code: \textsc{act} binds a principal's authorization to one specific act, such as a purchase, trip, flight, or remote session; \textsc{session} reuses a standing permission across acts; \textsc{agent} identifies only the machine, operator, or manufacturer; \textsc{none} states no tie. \textbf{D4} records an explicit rule for transfer or succession. \textbf{D5} has two parts: whether the name or the named model changes with the software version, and whether the document requires recording the AI model or automated-driving software. \textbf{D6} records gatekeeper approval (a permit, authorization, type approval, or allowlist). \textbf{D7} records whether verified identity grants access to places or services. \textbf{D8} records who can see the records. \textbf{D9} has two parts: records usable by the principal in a dispute, and a route through which an affected third party can complain, claim, or obtain data. \textbf{D10} records whether commerce is central. \textbf{D11} records whether the document requires recording the control mode at the time of an act: autonomous, directed by a present human, or remotely operated. For robots and vehicles, where liability for physical harm is the operative question, we also coded \emph{who answers}: the party a document makes answer for harm (user or owner, operating business, manufacturer or developer, insurer or fund, a split, or none). Each document also carries its \emph{source type}: industry and technical (operators', makers', and standards bodies' documents) or public law and policy (statutes, regulations, regulator notices, and government frameworks).

\subsection{Extraction and verification}

For every document, an extraction pass recorded a verbatim anchor of under twelve words and a summary for each dimension. For the first 40 software documents, a second pass reopened each document in a browser and searched its full text for terms tied to models, succession, third parties, disputes, per-action authorization, gating, and entry. For long regulatory texts that exceeded the retrieval window, targeted reads of the relevant provisions followed, such as record-keeping in the AI Act, supervisory functions in the Machinery Regulation, recordkeeping in the proposed drone rule, and transparency duties in Korea's AI act; the released table notes each truncation. After coding, four consistency rules were applied across the corpus: an \textsc{act} code names a principal; a duty to control a machine, or to disclose that a user faces an AI, is distinct from a duty to record the control mode; records shown to authorities are distinct from evidence available to the principal; and registration of a machine is an \textsc{agent} tie.

\subsection{Analysis and robustness}

One author coded the corpus. Tier differences were tested with permutation chi-square tests (5{,}000 permutations) and with the correlation between each measure and tier order, from software to robots to vehicles. Because the share of public law differs across tiers (11 of 55 software documents, 20 of 40 robot documents, and 30 of 40 vehicle documents), each cross-tier pattern was also tested within source type, and source-type contrasts were tested within tier. The relation between dispute routes and per-act binding was tested with a Mantel--Haenszel odds ratio stratified by tier, within each source type and across the corpus, with null distributions from 10{,}000 within-stratum permutations. Shares per tier were estimated with beta-binomial posteriors under a Jeffreys prior. A simulation reassigned a share $e$ of codes at random (2{,}000 to 3{,}000 runs per level), and a fragility index counted the fewest worst-case recodes that would erase a pattern. Within the software tier, a permutation trend test of D3 against the order of the four industry families, from identity to payments (20{,}000 permutations), tested whether per-act binding rises toward money.

\subsection{Action paths}

An action path is a step-by-step trace of one act through the components that would carry it out, from the machine's identification to a possible challenge, following the worked-path method of prior harness audits \cite{anon2026a}. We traced four paths, each anchored in a reported case: an AI dating assistant \cite{perez2026bee}, a credit dispute over an AI-assisted proof \cite{axios2026navier}, the court-supervised sale of a companion-AI platform \cite{unite2026characterai}, and a privately owned driverless car \cite{electrek2026cybercab,axios2026cybercab}. For each path we record what the coded documents bind today, what changes as identity infrastructure is adopted, and what remains unbound.

%=====================================================================
\section{Findings}
%=====================================================================

\begin{figure}[t]
\centering
\begin{tikzpicture}
\begin{axis}[width=\columnwidth, height=5.6cm, font=\footnotesize,
  xmin=0.6, xmax=3.4, ymin=0, ymax=0.85, xtick={1,2,3}, xticklabels={Software agents,Robots,Vehicles},
  ylabel={Share of documents}, yticklabel style={/pgf/number format/fixed},
  legend style={at={(0.5,1.02)},anchor=south,legend columns=2,draw=none,font=\scriptsize}]
\addplot[black, thick, densely dotted, mark=o, mark size=2.4pt] coordinates {(1,0.200) (2,0.500) (3,0.750)};
\addplot[black, thick, mark=*, error bars/.cd, y dir=both, y explicit] coordinates {(0.95,0.491) += (0,0.130) -= (0,0.129) (1.95,0.354) += (0,0.150) -= (0,0.137) (2.95,0.232) += (0,0.139) -= (0,0.114)};
\addplot[gray, thick, mark=triangle*, mark size=2.6pt, error bars/.cd, y dir=both, y explicit] coordinates {(1.00,0.152) += (0,0.104) -= (0,0.081) (2.00,0.427) += (0,0.152) -= (0,0.145) (3.00,0.622) += (0,0.140) -= (0,0.151)};
\addplot[gray, thick, dashed, mark=diamond*, mark size=2.6pt, error bars/.cd, y dir=both, y explicit] coordinates {(1.05,0.116) += (0,0.095) -= (0,0.069) (2.05,0.256) += (0,0.142) -= (0,0.120) (3.05,0.256) += (0,0.142) -= (0,0.120)};
\legend{Written by public law or policy, End user named as principal, Gatekeeper approval, Route for affected third party}
\end{axis}
\end{tikzpicture}
\caption{Across tiers, public law writes a growing share of the documents, gatekeeping rises, and the end user is named less often. Posterior means with 95\% credible intervals under a Jeffreys prior; the dotted line shows the observed share of documents from public law and policy.}
\label{fig:recede}
\end{figure}
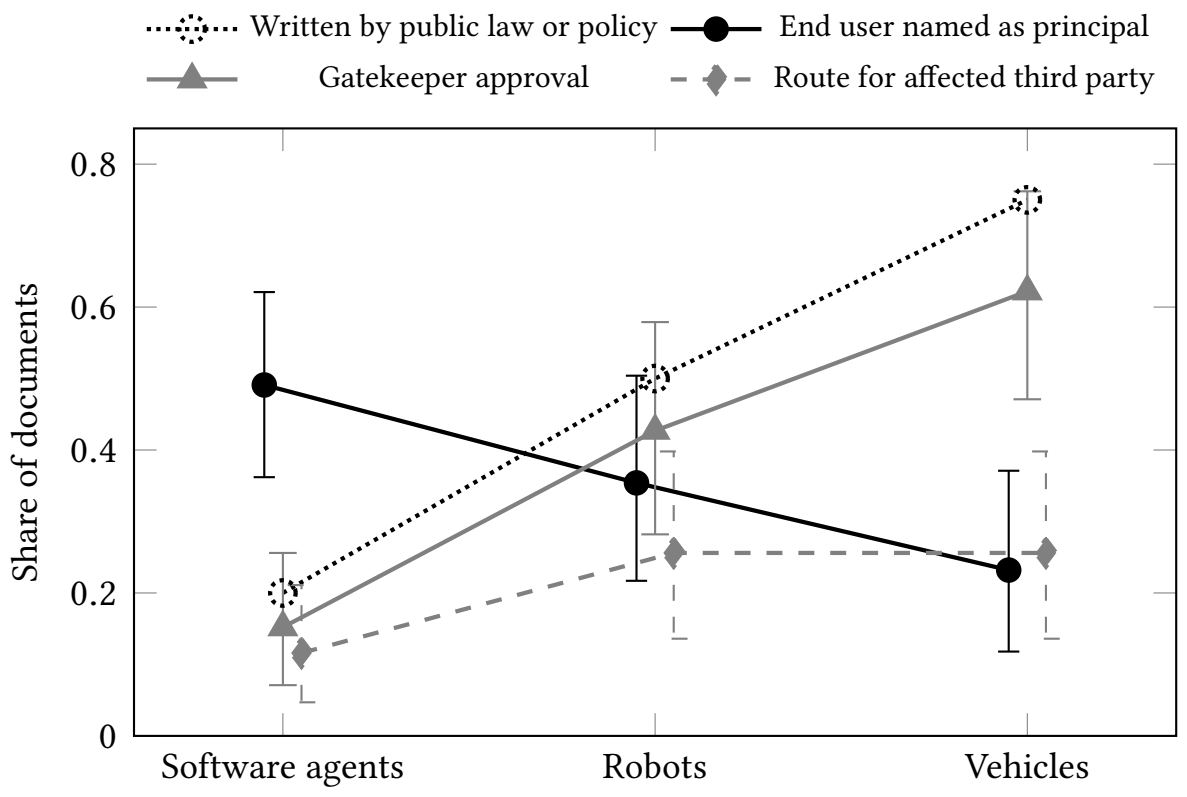

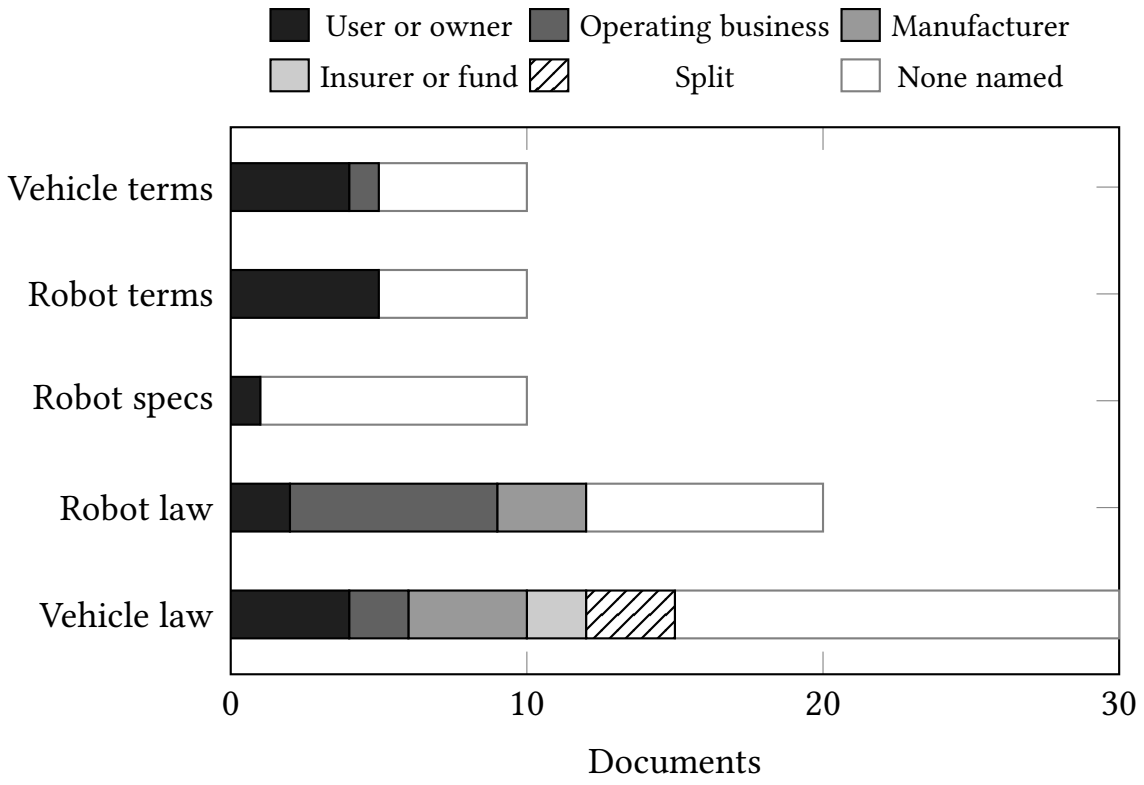
\begin{figure}[t]
\centering
\begin{tikzpicture}
\begin{axis}[
  xbar stacked, width=0.88\columnwidth, height=5.2cm,
  xmin=0, xmax=30, bar width=9pt,
  symbolic y coords={Vehicle terms,Robot terms,Robot specs,Robot law,Vehicle law},
  ytick=data, y dir=reverse, enlarge y limits=0.14,
  xlabel={Documents}, font=\footnotesize,
  legend style={at={(0.5,1.02)},anchor=south,legend columns=3,draw=none,font=\scriptsize}]
\addplot[fill=black!88,draw=black] coordinates {(4,Vehicle terms) (5,Robot terms) (1,Robot specs) (2,Robot law) (4,Vehicle law)};
\addplot[fill=black!62,draw=black] coordinates {(1,Vehicle terms) (0,Robot terms) (0,Robot specs) (7,Robot law) (2,Vehicle law)};
\addplot[fill=black!40,draw=black] coordinates {(0,Vehicle terms) (0,Robot terms) (0,Robot specs) (3,Robot law) (4,Vehicle law)};
\addplot[fill=black!20,draw=black] coordinates {(0,Vehicle terms) (0,Robot terms) (0,Robot specs) (0,Robot law) (2,Vehicle law)};
\addplot[pattern=north east lines,draw=black] coordinates {(0,Vehicle terms) (0,Robot terms) (0,Robot specs) (0,Robot law) (3,Vehicle law)};
\addplot[fill=white,draw=gray] coordinates {(5,Vehicle terms) (5,Robot terms) (9,Robot specs) (8,Robot law) (15,Vehicle law)};
\legend{User or owner,Operating business,Manufacturer,Insurer or fund,Split,None named}
\end{axis}
\end{tikzpicture}
\caption{Who answers for harm in the 80 robot and vehicle documents, by source (terms: makers' and operators' terms; law: statutes, regulations, and regulator guidance). Private terms place harm on the user; public law places it mostly on businesses, manufacturers, and insurers.}
\label{fig:answers}
\end{figure}

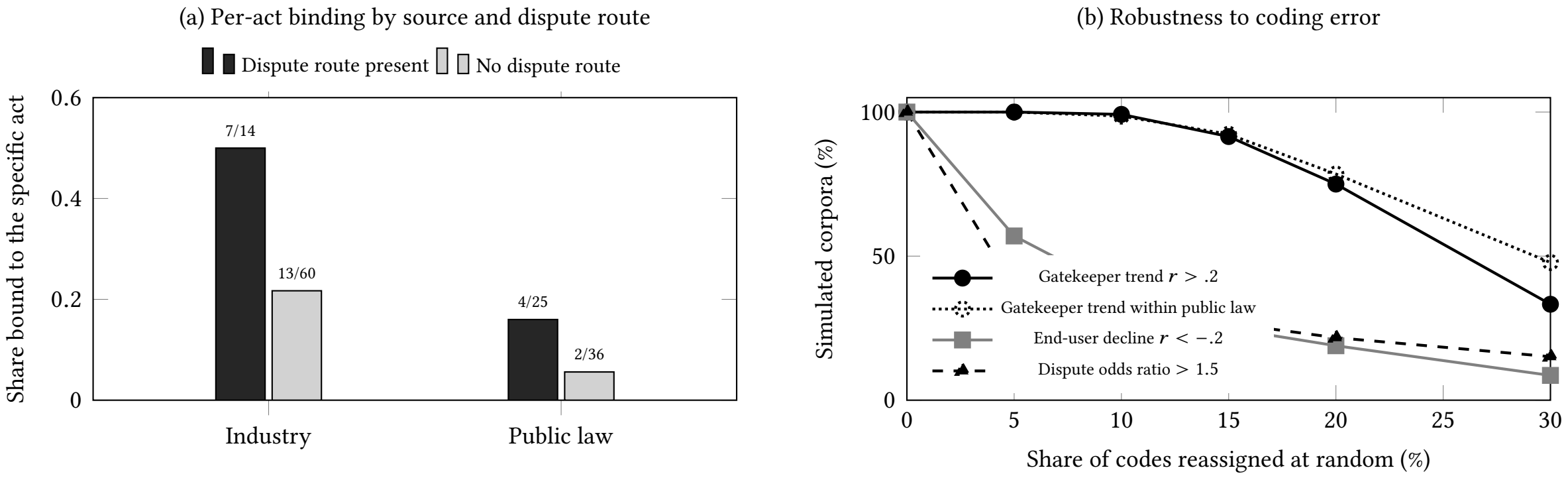
\begin{figure*}[t]
\centering
\begin{tikzpicture}
\begin{axis}[name=disp, width=0.45\textwidth, height=4.6cm, font=\footnotesize,
  ybar, bar width=14pt, ymin=0, ymax=0.6, enlarge x limits=0.6,
  symbolic x coords={Industry,Public law}, xtick=data,
  ylabel={Share bound to the specific act},
  legend style={at={(0.5,1.02)},anchor=south,legend columns=2,draw=none,font=\scriptsize},
  nodes near coords, nodes near coords style={font=\tiny},
  point meta=explicit symbolic,
  title={(a) Per-act binding by source and dispute route}, title style={yshift=10pt}]
\addplot[fill=black!85] coordinates {(Industry,0.500) [7/14] (Public law,0.160) [4/25]};
\addplot[fill=gray!35] coordinates {(Industry,0.217) [13/60] (Public law,0.056) [2/36]};
\legend{Dispute route present, No dispute route}
\end{axis}
\begin{axis}[at={(disp.east)}, anchor=west, xshift=1.7cm, width=0.45\textwidth, height=4.6cm, font=\footnotesize,
  xmin=0, xmax=30, ymin=0, ymax=105, xlabel={Share of codes reassigned at random (\%)}, ylabel={Simulated corpora (\%)},
  legend style={at={(0.02,0.02)},anchor=south west,draw=none,font=\tiny},
  title={(b) Robustness to coding error}, title style={yshift=10pt}]
\addplot[black, thick, mark=*] coordinates {(0,100) (5,100.0) (10,99.2) (15,91.5) (20,75.0) (30,33.3)};
\addplot[black, thick, densely dotted, mark=o] coordinates {(0,100) (5,100.0) (10,98.6) (15,92.3) (20,78.5) (30,47.8)};
\addplot[gray, thick, mark=square*] coordinates {(0,100) (5,57.0) (10,37.6) (15,24.9) (20,18.9) (30,8.6)};
\addplot[black, thick, dashed, mark=triangle*] coordinates {(0,100) (5,39.0) (10,31.1) (15,26.7) (20,21.7) (30,15.1)};
\legend{Gatekeeper trend $r>.2$, Gatekeeper trend within public law, End-user decline $r<-.2$, Dispute odds ratio $>1.5$}
\end{axis}
\end{tikzpicture}
\caption{Records follow claims, and the cross-tier patterns differ in robustness. (a) Share of documents binding a specific act to a principal, by source type and by whether the document gives a party a dispute route. Within industry, the odds ratio stratified by tier is 4.0 (permutation $p = .028$); in public law, routes bind the act in 4 of 25 documents, three of them drone flight rules. (b) Share of simulated corpora preserving each pattern when a given share of the relevant codes is reassigned at random. The rise of gatekeeping survives 15\% random recoding in more than 90\% of simulated corpora; the decline of the named principal and the dispute-route association weaken quickly.}
\label{fig:robust}
\end{figure*}

Sections~\ref{sec:rq1}--\ref{sec:rq4} answer the four questions from the coded corpus. Figure~\ref{fig:heat} summarizes the coded measures by family and tier, Figure~\ref{fig:ladder} shows the per-act ladder, Figure~\ref{fig:recede} the cross-tier shift, Figure~\ref{fig:answers} who answers for harm, and Figure~\ref{fig:robust} the central regularity and its robustness.

\begin{figure*}[t]
\centering
\begin{tikzpicture}[x=0.95cm,y=0.44cm,font=\scriptsize]
\draw[thick] (0.53,1.75) -- (5.17,1.75); \node[anchor=south] at (2.85,1.75) {\textbf{Software agents}};
\draw[thick] (5.28,1.75) -- (8.97,1.75); \node[anchor=south] at (7.12,1.75) {\textbf{Robots}};
\draw[thick] (9.08,1.75) -- (12.77,1.75); \node[anchor=south] at (10.93,1.75) {\textbf{Autonomous vehicles}};
\node[anchor=south,align=center] at (0.95,0.05) {Identity\\($n=12$)};
\node[anchor=south,align=center] at (1.90,0.05) {Web\\($n=10$)};
\node[anchor=south,align=center] at (2.85,0.05) {Authz.\\($n=10$)};
\node[anchor=south,align=center] at (3.80,0.05) {Payments\\($n=12$)};
\node[anchor=south,align=center] at (4.75,0.05) {Law\\($n=11$)};
\node[anchor=south,align=center] at (5.70,0.05) {Makers\\($n=10$)};
\node[anchor=south,align=center] at (6.65,0.05) {Specs\\($n=10$)};
\node[anchor=south,align=center] at (7.60,0.05) {Public\\($n=10$)};
\node[anchor=south,align=center] at (8.55,0.05) {Regul.\\($n=10$)};
\node[anchor=south,align=center] at (9.50,0.05) {Operators\\($n=10$)};
\node[anchor=south,align=center] at (10.45,0.05) {U.S. fed.\\($n=10$)};
\node[anchor=south,align=center] at (11.40,0.05) {U.S. state\\($n=10$)};
\node[anchor=south,align=center] at (12.35,0.05) {Intl.\\($n=10$)};
\node[anchor=east] at (0.45,-0.50) {End user named as principal};
\fill[black!8] (0.53,-1) rectangle (1.37,0); \node[text=black] at (0.95,-0.50) {1};
\fill[black!50] (1.48,-1) rectangle (2.32,0); \node[text=black] at (1.90,-0.50) {5};
\fill[black!90] (2.43,-1) rectangle (3.27,0); \node[text=white] at (2.85,-0.50) {9};
\fill[black!75] (3.38,-1) rectangle (4.22,0); \node[text=white] at (3.80,-0.50) {9};
\fill[black!27] (4.33,-1) rectangle (5.17,0); \node[text=black] at (4.75,-0.50) {3};
\fill[black!50] (5.28,-1) rectangle (6.12,0); \node[text=black] at (5.70,-0.50) {5};
\fill[black!10] (6.23,-1) rectangle (7.07,0); \node[text=black] at (6.65,-0.50) {1};
\fill[black!50] (7.18,-1) rectangle (8.02,0); \node[text=black] at (7.60,-0.50) {5};
\fill[black!30] (8.13,-1) rectangle (8.97,0); \node[text=black] at (8.55,-0.50) {3};
\fill[black!50] (9.08,-1) rectangle (9.92,0); \node[text=black] at (9.50,-0.50) {5};
\fill[black!0] (10.03,-1) rectangle (10.87,0); \node[text=black] at (10.45,-0.50) {0};
\fill[black!0] (10.98,-1) rectangle (11.82,0); \node[text=black] at (11.40,-0.50) {0};
\fill[black!40] (11.93,-1) rectangle (12.77,0); \node[text=black] at (12.35,-0.50) {4};
\node[anchor=east] at (0.45,-1.50) {Bound to the specific act};
\fill[black!0] (0.53,-2) rectangle (1.37,-1); \node[text=black] at (0.95,-1.50) {0};
\fill[black!0] (1.48,-2) rectangle (2.32,-1); \node[text=black] at (1.90,-1.50) {0};
\fill[black!40] (2.43,-2) rectangle (3.27,-1); \node[text=black] at (2.85,-1.50) {4};
\fill[black!67] (3.38,-2) rectangle (4.22,-1); \node[text=white] at (3.80,-1.50) {8};
\fill[black!9] (4.33,-2) rectangle (5.17,-1); \node[text=black] at (4.75,-1.50) {1};
\fill[black!20] (5.28,-2) rectangle (6.12,-1); \node[text=black] at (5.70,-1.50) {2};
\fill[black!10] (6.23,-2) rectangle (7.07,-1); \node[text=black] at (6.65,-1.50) {1};
\fill[black!30] (7.18,-2) rectangle (8.02,-1); \node[text=black] at (7.60,-1.50) {3};
\fill[black!20] (8.13,-2) rectangle (8.97,-1); \node[text=black] at (8.55,-1.50) {2};
\fill[black!50] (9.08,-2) rectangle (9.92,-1); \node[text=black] at (9.50,-1.50) {5};
\fill[black!0] (10.03,-2) rectangle (10.87,-1); \node[text=black] at (10.45,-1.50) {0};
\fill[black!0] (10.98,-2) rectangle (11.82,-1); \node[text=black] at (11.40,-1.50) {0};
\fill[black!0] (11.93,-2) rectangle (12.77,-1); \node[text=black] at (12.35,-1.50) {0};
\node[anchor=east] at (0.45,-2.50) {Dispute evidence for principal};
\fill[black!0] (0.53,-3) rectangle (1.37,-2); \node[text=black] at (0.95,-2.50) {0};
\fill[black!0] (1.48,-3) rectangle (2.32,-2); \node[text=black] at (1.90,-2.50) {0};
\fill[black!10] (2.43,-3) rectangle (3.27,-2); \node[text=black] at (2.85,-2.50) {1};
\fill[black!42] (3.38,-3) rectangle (4.22,-2); \node[text=black] at (3.80,-2.50) {5};
\fill[black!9] (4.33,-3) rectangle (5.17,-2); \node[text=black] at (4.75,-2.50) {1};
\fill[black!20] (5.28,-3) rectangle (6.12,-2); \node[text=black] at (5.70,-2.50) {2};
\fill[black!0] (6.23,-3) rectangle (7.07,-2); \node[text=black] at (6.65,-2.50) {0};
\fill[black!10] (7.18,-3) rectangle (8.02,-2); \node[text=black] at (7.60,-2.50) {1};
\fill[black!20] (8.13,-3) rectangle (8.97,-2); \node[text=black] at (8.55,-2.50) {2};
\fill[black!10] (9.08,-3) rectangle (9.92,-2); \node[text=black] at (9.50,-2.50) {1};
\fill[black!0] (10.03,-3) rectangle (10.87,-2); \node[text=black] at (10.45,-2.50) {0};
\fill[black!0] (10.98,-3) rectangle (11.82,-2); \node[text=black] at (11.40,-2.50) {0};
\fill[black!10] (11.93,-3) rectangle (12.77,-2); \node[text=black] at (12.35,-2.50) {1};
\node[anchor=east] at (0.45,-3.50) {Route for affected third party};
\fill[black!8] (0.53,-4) rectangle (1.37,-3); \node[text=black] at (0.95,-3.50) {1};
\fill[black!0] (1.48,-4) rectangle (2.32,-3); \node[text=black] at (1.90,-3.50) {0};
\fill[black!0] (2.43,-4) rectangle (3.27,-3); \node[text=black] at (2.85,-3.50) {0};
\fill[black!0] (3.38,-4) rectangle (4.22,-3); \node[text=black] at (3.80,-3.50) {0};
\fill[black!45] (4.33,-4) rectangle (5.17,-3); \node[text=black] at (4.75,-3.50) {5};
\fill[black!20] (5.28,-4) rectangle (6.12,-3); \node[text=black] at (5.70,-3.50) {2};
\fill[black!10] (6.23,-4) rectangle (7.07,-3); \node[text=black] at (6.65,-3.50) {1};
\fill[black!20] (7.18,-4) rectangle (8.02,-3); \node[text=black] at (7.60,-3.50) {2};
\fill[black!50] (8.13,-4) rectangle (8.97,-3); \node[text=black] at (8.55,-3.50) {5};
\fill[black!10] (9.08,-4) rectangle (9.92,-3); \node[text=black] at (9.50,-3.50) {1};
\fill[black!10] (10.03,-4) rectangle (10.87,-3); \node[text=black] at (10.45,-3.50) {1};
\fill[black!50] (10.98,-4) rectangle (11.82,-3); \node[text=black] at (11.40,-3.50) {5};
\fill[black!30] (11.93,-4) rectangle (12.77,-3); \node[text=black] at (12.35,-3.50) {3};
\node[anchor=east] at (0.45,-4.50) {Gatekeeper approval};
\fill[black!0] (0.53,-5) rectangle (1.37,-4); \node[text=black] at (0.95,-4.50) {0};
\fill[black!20] (1.48,-5) rectangle (2.32,-4); \node[text=black] at (1.90,-4.50) {2};
\fill[black!10] (2.43,-5) rectangle (3.27,-4); \node[text=black] at (2.85,-4.50) {1};
\fill[black!33] (3.38,-5) rectangle (4.22,-4); \node[text=black] at (3.80,-4.50) {4};
\fill[black!9] (4.33,-5) rectangle (5.17,-4); \node[text=black] at (4.75,-4.50) {1};
\fill[black!30] (5.28,-5) rectangle (6.12,-4); \node[text=black] at (5.70,-4.50) {3};
\fill[black!0] (6.23,-5) rectangle (7.07,-4); \node[text=black] at (6.65,-4.50) {0};
\fill[black!80] (7.18,-5) rectangle (8.02,-4); \node[text=white] at (7.60,-4.50) {8};
\fill[black!60] (8.13,-5) rectangle (8.97,-4); \node[text=white] at (8.55,-4.50) {6};
\fill[black!10] (9.08,-5) rectangle (9.92,-4); \node[text=black] at (9.50,-4.50) {1};
\fill[black!70] (10.03,-5) rectangle (10.87,-4); \node[text=white] at (10.45,-4.50) {7};
\fill[black!70] (10.98,-5) rectangle (11.82,-4); \node[text=white] at (11.40,-4.50) {7};
\fill[black!100] (11.93,-5) rectangle (12.77,-4); \node[text=white] at (12.35,-4.50) {10};
\node[anchor=east] at (0.45,-5.50) {Identity grants access};
\fill[black!25] (0.53,-6) rectangle (1.37,-5); \node[text=black] at (0.95,-5.50) {3};
\fill[black!60] (1.48,-6) rectangle (2.32,-5); \node[text=white] at (1.90,-5.50) {6};
\fill[black!40] (2.43,-6) rectangle (3.27,-5); \node[text=black] at (2.85,-5.50) {4};
\fill[black!50] (3.38,-6) rectangle (4.22,-5); \node[text=black] at (3.80,-5.50) {6};
\fill[black!18] (4.33,-6) rectangle (5.17,-5); \node[text=black] at (4.75,-5.50) {2};
\fill[black!30] (5.28,-6) rectangle (6.12,-5); \node[text=black] at (5.70,-5.50) {3};
\fill[black!0] (6.23,-6) rectangle (7.07,-5); \node[text=black] at (6.65,-5.50) {0};
\fill[black!80] (7.18,-6) rectangle (8.02,-5); \node[text=white] at (7.60,-5.50) {8};
\fill[black!30] (8.13,-6) rectangle (8.97,-5); \node[text=black] at (8.55,-5.50) {3};
\fill[black!50] (9.08,-6) rectangle (9.92,-5); \node[text=black] at (9.50,-5.50) {5};
\fill[black!40] (10.03,-6) rectangle (10.87,-5); \node[text=black] at (10.45,-5.50) {4};
\fill[black!40] (10.98,-6) rectangle (11.82,-5); \node[text=black] at (11.40,-5.50) {4};
\fill[black!50] (11.93,-6) rectangle (12.77,-5); \node[text=black] at (12.35,-5.50) {5};
\node[anchor=east] at (0.45,-6.50) {Name or model tied to version};
\fill[black!75] (0.53,-7) rectangle (1.37,-6); \node[text=white] at (0.95,-6.50) {9};
\fill[black!0] (1.48,-7) rectangle (2.32,-6); \node[text=black] at (1.90,-6.50) {0};
\fill[black!0] (2.43,-7) rectangle (3.27,-6); \node[text=black] at (2.85,-6.50) {0};
\fill[black!0] (3.38,-7) rectangle (4.22,-6); \node[text=black] at (3.80,-6.50) {0};
\fill[black!0] (4.33,-7) rectangle (5.17,-6); \node[text=black] at (4.75,-6.50) {0};
\fill[black!10] (5.28,-7) rectangle (6.12,-6); \node[text=black] at (5.70,-6.50) {1};
\fill[black!70] (6.23,-7) rectangle (7.07,-6); \node[text=white] at (6.65,-6.50) {7};
\fill[black!0] (7.18,-7) rectangle (8.02,-6); \node[text=black] at (7.60,-6.50) {0};
\fill[black!20] (8.13,-7) rectangle (8.97,-6); \node[text=black] at (8.55,-6.50) {2};
\fill[black!0] (9.08,-7) rectangle (9.92,-6); \node[text=black] at (9.50,-6.50) {0};
\fill[black!0] (10.03,-7) rectangle (10.87,-6); \node[text=black] at (10.45,-6.50) {0};
\fill[black!0] (10.98,-7) rectangle (11.82,-6); \node[text=black] at (11.40,-6.50) {0};
\fill[black!50] (11.93,-7) rectangle (12.77,-6); \node[text=black] at (12.35,-6.50) {5};
\node[anchor=east] at (0.45,-7.50) {Model or driving software recorded};
\fill[black!0] (0.53,-8) rectangle (1.37,-7); \node[text=black] at (0.95,-7.50) {0};
\fill[black!0] (1.48,-8) rectangle (2.32,-7); \node[text=black] at (1.90,-7.50) {0};
\fill[black!0] (2.43,-8) rectangle (3.27,-7); \node[text=black] at (2.85,-7.50) {0};
\fill[black!0] (3.38,-8) rectangle (4.22,-7); \node[text=black] at (3.80,-7.50) {0};
\fill[black!9] (4.33,-8) rectangle (5.17,-7); \node[text=black] at (4.75,-7.50) {1};
\fill[black!20] (5.28,-8) rectangle (6.12,-7); \node[text=black] at (5.70,-7.50) {2};
\fill[black!40] (6.23,-8) rectangle (7.07,-7); \node[text=black] at (6.65,-7.50) {4};
\fill[black!0] (7.18,-8) rectangle (8.02,-7); \node[text=black] at (7.60,-7.50) {0};
\fill[black!30] (8.13,-8) rectangle (8.97,-7); \node[text=black] at (8.55,-7.50) {3};
\fill[black!0] (9.08,-8) rectangle (9.92,-7); \node[text=black] at (9.50,-7.50) {0};
\fill[black!20] (10.03,-8) rectangle (10.87,-7); \node[text=black] at (10.45,-7.50) {2};
\fill[black!0] (10.98,-8) rectangle (11.82,-7); \node[text=black] at (11.40,-7.50) {0};
\fill[black!60] (11.93,-8) rectangle (12.77,-7); \node[text=white] at (12.35,-7.50) {6};
\node[anchor=east] at (0.45,-8.50) {Control mode at the act recorded};
\fill[black!0] (0.53,-9) rectangle (1.37,-8); \node[text=black] at (0.95,-8.50) {0};
\fill[black!0] (1.48,-9) rectangle (2.32,-8); \node[text=black] at (1.90,-8.50) {0};
\fill[black!0] (2.43,-9) rectangle (3.27,-8); \node[text=black] at (2.85,-8.50) {0};
\fill[black!25] (3.38,-9) rectangle (4.22,-8); \node[text=black] at (3.80,-8.50) {3};
\fill[black!0] (4.33,-9) rectangle (5.17,-8); \node[text=black] at (4.75,-8.50) {0};
\fill[black!0] (5.28,-9) rectangle (6.12,-8); \node[text=black] at (5.70,-8.50) {0};
\fill[black!10] (6.23,-9) rectangle (7.07,-8); \node[text=black] at (6.65,-8.50) {1};
\fill[black!0] (7.18,-9) rectangle (8.02,-8); \node[text=black] at (7.60,-8.50) {0};
\fill[black!0] (8.13,-9) rectangle (8.97,-8); \node[text=black] at (8.55,-8.50) {0};
\fill[black!10] (9.08,-9) rectangle (9.92,-8); \node[text=black] at (9.50,-8.50) {1};
\fill[black!20] (10.03,-9) rectangle (10.87,-8); \node[text=black] at (10.45,-8.50) {2};
\fill[black!0] (10.98,-9) rectangle (11.82,-8); \node[text=black] at (11.40,-8.50) {0};
\fill[black!30] (11.93,-9) rectangle (12.77,-8); \node[text=black] at (12.35,-8.50) {3};
\node[anchor=east] at (0.45,-9.50) {Explicit transfer rule};
\fill[black!8] (0.53,-10) rectangle (1.37,-9); \node[text=black] at (0.95,-9.50) {1};
\fill[black!0] (1.48,-10) rectangle (2.32,-9); \node[text=black] at (1.90,-9.50) {0};
\fill[black!0] (2.43,-10) rectangle (3.27,-9); \node[text=black] at (2.85,-9.50) {0};
\fill[black!0] (3.38,-10) rectangle (4.22,-9); \node[text=black] at (3.80,-9.50) {0};
\fill[black!0] (4.33,-10) rectangle (5.17,-9); \node[text=black] at (4.75,-9.50) {0};
\fill[black!40] (5.28,-10) rectangle (6.12,-9); \node[text=black] at (5.70,-9.50) {4};
\fill[black!0] (6.23,-10) rectangle (7.07,-9); \node[text=black] at (6.65,-9.50) {0};
\fill[black!10] (7.18,-10) rectangle (8.02,-9); \node[text=black] at (7.60,-9.50) {1};
\fill[black!70] (8.13,-10) rectangle (8.97,-9); \node[text=white] at (8.55,-9.50) {7};
\fill[black!0] (9.08,-10) rectangle (9.92,-9); \node[text=black] at (9.50,-9.50) {0};
\fill[black!10] (10.03,-10) rectangle (10.87,-9); \node[text=black] at (10.45,-9.50) {1};
\fill[black!0] (10.98,-10) rectangle (11.82,-9); \node[text=black] at (11.40,-9.50) {0};
\fill[black!0] (11.93,-10) rectangle (12.77,-9); \node[text=black] at (12.35,-9.50) {0};
\draw[gray] (5.22,-10.1) -- (5.22,1.6); \draw[gray] (9.03,-10.1) -- (9.03,1.6);
\end{tikzpicture}
\caption{Coded measures by family and tier (135 documents). Cells show the number of documents; shading shows the share of the family. Within each tier, families run from the parties that deploy machines (left) toward public law and policy (right).}
\label{fig:heat}
\end{figure*}

\begin{figure}[t]
\centering
\begin{tikzpicture}
\begin{axis}[
  xbar stacked, width=0.86\columnwidth, height=7.6cm,
  xmin=0, xmax=12.5, bar width=6pt,
  symbolic y coords={S Identity,S Web access,S Authorization,S Payments,S Law and policy,R Makers,R Specifications,R Public space,R Regulation,V Operators,V U.S. federal,V U.S. state,V International},
  yticklabels={Identity,Web access,Authorization,Payments,Law and policy,Makers,Specifications,Public space,Regulation,Operators,U.S. federal,U.S. state,International},
  ytick=data, y dir=reverse,
  xlabel={Documents}, font=\footnotesize,
  legend style={at={(0.5,1.02)},anchor=south,legend columns=4,draw=none,font=\scriptsize},
  enlarge y limits=0.05]
\addplot[fill=gray!12,draw=gray] coordinates {(6,S Identity) (1,S Web access) (0,S Authorization) (1,S Payments) (4,S Law and policy) (7,R Makers) (2,R Specifications) (0,R Public space) (3,R Regulation) (0,V Operators) (3,V U.S. federal) (0,V U.S. state) (2,V International)};
\addplot[fill=gray!42,draw=gray] coordinates {(5,S Identity) (9,S Web access) (1,S Authorization) (2,S Payments) (6,S Law and policy) (0,R Makers) (7,R Specifications) (6,R Public space) (5,R Regulation) (4,V Operators) (7,V U.S. federal) (10,V U.S. state) (6,V International)};
\addplot[fill=gray!72,draw=gray] coordinates {(1,S Identity) (0,S Web access) (5,S Authorization) (1,S Payments) (0,S Law and policy) (1,R Makers) (0,R Specifications) (1,R Public space) (0,R Regulation) (1,V Operators) (0,V U.S. federal) (0,V U.S. state) (2,V International)};
\addplot[fill=black!90,draw=black] coordinates {(0,S Identity) (0,S Web access) (4,S Authorization) (8,S Payments) (1,S Law and policy) (2,R Makers) (1,R Specifications) (3,R Public space) (2,R Regulation) (5,V Operators) (0,V U.S. federal) (0,V U.S. state) (0,V International)};
\legend{\textsc{none},\textsc{agent},\textsc{session},\textsc{act}}
\end{axis}
\node[font=\scriptsize\bfseries,rotate=90] at (-1.95,5.25) {Software};
\node[font=\scriptsize\bfseries,rotate=90] at (-1.95,3.0) {Robots};
\node[font=\scriptsize\bfseries,rotate=90] at (-1.95,1.0) {Vehicles};
\end{tikzpicture}
\caption{How tightly one act is tied to a principal (D3), by family. Tiers are labeled at left. Per-act ties (\textsc{act}) concentrate in payments, authorization drafts, ride bookings, and drone flight rules.}
\label{fig:ladder}
\end{figure}
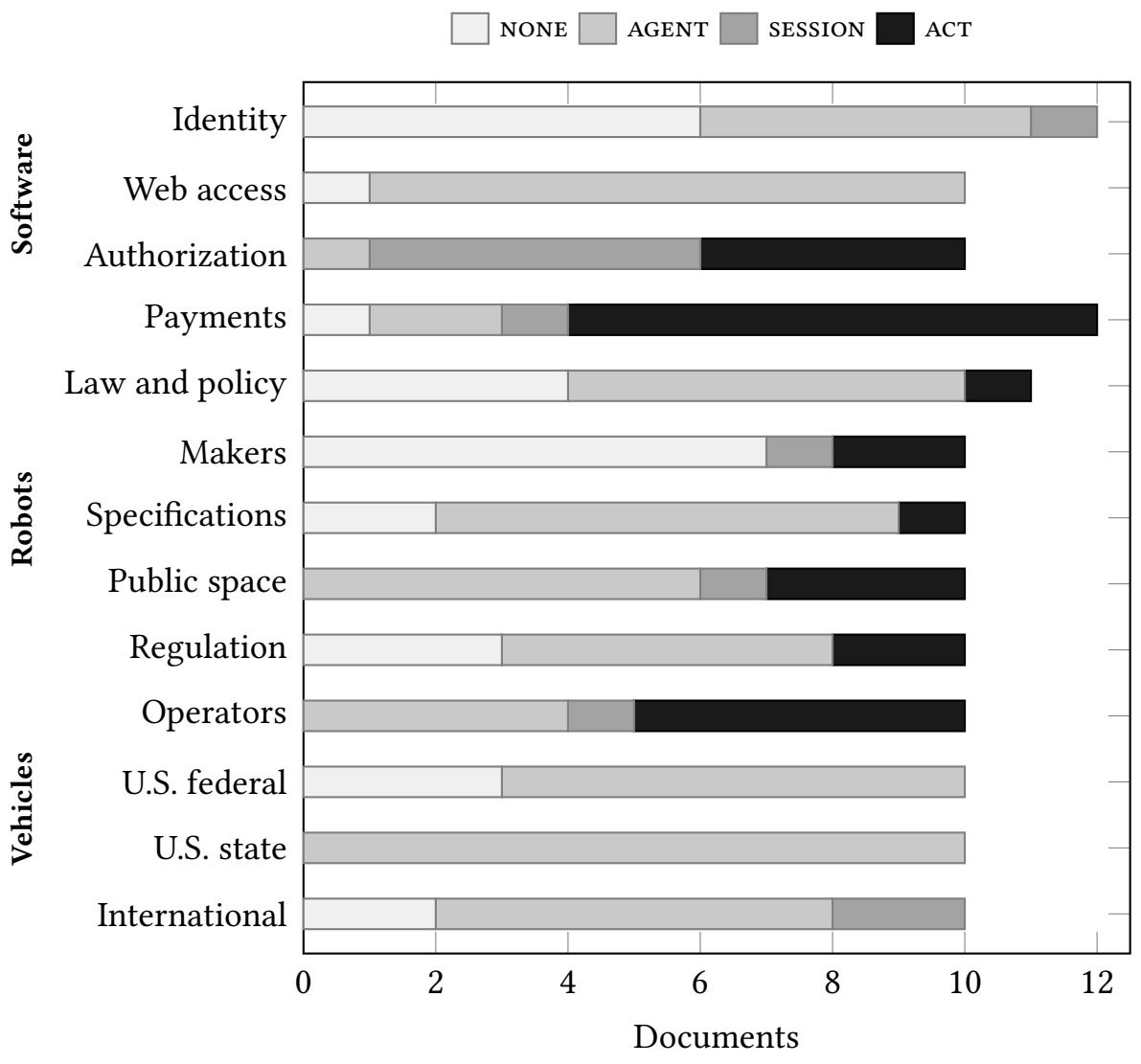

\subsection{RQ1: What the documents bind}
\label{sec:rq1}

\paragraph{Every tier binds the machine to its operator.} An operator-only tie is the most common per-act code in each tier: 23 of 55 software documents, 18 of 40 robot documents, and 27 of 40 vehicle documents (Figure~\ref{fig:ladder}). The instruments differ and the binding is the same. Naming registries bind a software agent to a domain, a key, and a version; the ANS v2 draft scopes itself to registrations and their lifecycle and leaves agent actions outside it \cite{ansv2}. Web-access schemes sign each request with the operator's key: Cloudflare describes the chain from website owner to bot operator to end user as transitive trust \cite{cfwba}, and OpenAI's cloud browser signs as \path{chatgpt.com} while visiting sites on a user's behalf \cite{openaiaccess}. Enterprise platforms record the employee who created an agent as its sponsor \cite{entraagentid}. Drone rules bind an aircraft to a registration number and its owner's legal name \cite{faa48,chinadrone}, and delivery-robot rules require a unique device number and the operator's contact \cite{wvpdd,nvpdd,wehopdd}. Vehicle rules bind a driving system to the fleet operator through permits, first-responder plans, and type approval \cite{texas2025sb2807,cadmvavim,eu2022adsta}.

\paragraph{A specific act is bound to a principal in 26 documents, through four instruments.} Payment mandates are the first and the most developed. Google's Agent Payments Protocol (AP2) distinguishes an \emph{open mandate}, in which the user states limits in advance (a price cap, a product category), from a \emph{closed mandate}, which the user signs for one specific checkout; it binds the closed mandate to a digest of the merchant-signed cart and prevents one approval from covering a different cart \cite{ap2spec}. Mastercard's Verifiable Intent links identity, intent, and action in one record \cite{fourez2026vi}, Mastercard admits only registered agents and verifies each transaction against authenticated user intent \cite{mcagentpay}, and four authorization documents bind approval to individual operations \cite{fane2026aip,liu2026integration,rosenberg2026aauth,openidagentic}. Bookings are the second: five robotaxi terms, rules, and privacy notices tie each trip to the rider's account \cite{waymotos,teslarideshare,waymoprivacy}, and a sidewalk-delivery operator ties each delivery to the customer's account \cite{starshipprivacy}. Flight rules are the third: the United Kingdom requires each drone to broadcast its operator's registration number during every flight \cite{ukcaa3172}, and Chinese national and municipal rules require a flight application or plan before controlled flights \cite{chinadrone,shanghaidrone}. Supervised sessions are the fourth: a household humanoid lets a remote expert take control only in a session the owner schedules \cite{onexneo}, Singapore's framework places human approval at high-stakes checkpoints \cite{imdaagentic}, and the AI Act requires certain high-risk systems to log each period of use and the natural persons who verified its results \cite{euaiact}. The rate of per-act binding is similar across tiers (13, 8, and 5 documents; permutation $p = .40$), and industry writes most of it (20 of 74 industry documents against 6 of 61 public-law documents). Within software, it rises with proximity to money: 8 of 12 payment documents bind the act, against none of 22 naming and web-access documents (permutation trend $r = .62$, $p < .001$).

\emph{Answer to RQ1.} Every tier binds the machine to its operator by domain, key, registration, marker, or permit. A specific act is bound to a principal in one document in five, through payment mandates, bookings, flight rules, and supervised sessions, most of them written by industry.

\subsection{RQ2: Why binding differs}
\label{sec:rq2}

\paragraph{Industry binds the act where a claim needs the record.} The payment documents explain in their own terms why per-act binding rises toward money. AP2 assembles mandates and receipts into a non-repudiable record for dispute resolution \cite{ap2spec}; Mastercard promises an audit trail that lets all parties resolve disputes \cite{fourez2026vi}; Visa names chargeback reduction as a goal \cite{visatapgh}. These records serve a legal machinery that already allocates loss among cardholders, merchants, and issuers: a cardholder who denies a charge obliges the issuer to investigate \cite{fcba}, and the cardholder's liability for unauthorized use is capped \cite{tila1643}, so the burden of showing authorization sits with the parties that hold the records. A payment protocol outside that machinery shows the converse: x402 settles each agent payment on a blockchain, offers the payer no chargeback, and binds the agent's wallet to the payment while recording no user's approval \cite{x402}. Across the 74 industry documents the same relation holds (Figure~\ref{fig:robust}a). Documents that give a party a dispute route, either evidence the principal can use or a route for an affected third party, bind the specific act in 7 of 14 cases, against 13 of 60 without one (odds ratio 4.0 stratified by tier, permutation $p = .028$); in software, 5 of 7 against 7 of 37. The vehicle tier shows whose claim decides whom the record serves. Its five per-act ties sit in operators' bookings, where the claim belongs to the operator: the booking record supports cleaning fees, damage charges, and the rider's indemnity of the operator \cite{waymotos,teslarideshare}. The party that holds the claim determines who can use the record.

\paragraph{Public law opens routes and leaves the act unrecorded.} Public-law documents give a party a dispute route in 25 of 61 cases, and 4 of those 25 bind the specific act: three drone flight rules and the AI Act's log of each period of use \cite{ukcaa3172,shanghaidrone,eudrone945,euaiact}. The software law family opens routes in six of eleven laws: California gives people harmed by companion chatbots a private right of action \cite{casb243}, Colorado gives consumers a right to correct data and to appeal consequential decisions with human review \cite{coloradoai}, and Korea requires an explanation of high-impact results to the people affected \cite{koreaaibasic}. Vehicle law opens complaint routes, insurance claims, and claims against manufacturers in 10 of 30 documents \cite{kyhb7,ukaps,shenzhenicv}. In both families the record of which principal authorized the act stays outside the law. Pooled across source types, the relation between routes and per-act records therefore weakens (odds ratio 2.2 stratified by tier, $p = .044$; 3.4 stratified by tier and source type, $p = .014$). The difference lies in the burden of proof. The chargeback obliges the party holding the records to show authorization; a private right of action, an appeal, or an insurance claim leaves that burden with the person who complains. A route to complain arrives in public law before the evidence the complaint will need.

\paragraph{Where a regulator holds the claim, records go to the regulator.} Nine vehicle documents require recording the driving software or the control mode at the time of an act, and eight of them are public law; the ninth is an operator's plan filed with a state police agency \cite{teslafrip}. EU type approval of automated driving systems requires logging system activation and remote-intervention inputs \cite{eu2022adsta}; Germany's ordinance logs activation, deactivation, and the technical supervisor's release of alternative manoeuvres together with the software version \cite{afgbv}; Shenzhen requires the operating status, driving mode, and video for at least 90 seconds before an incident \cite{shenzhenicv}; UN Regulations 171 and 185 require identification of the software \cite{unr171,unr185}; and NHTSA's crash-reporting order and its consent order with Cruise require the system's engagement status, its version, and whether vehicles operated without a driver \cite{nhtsasgo,nhtsacruise}. Gatekeeper approval appears in 25 of 40 vehicle documents. Beijing adds the alternative: owners, managers, and users may query the driving and accident data, while operators supply accident data to the police \cite{beijingav}. The records answer the regulator's questions, whether the system complied and whether it was engaged, and they surface when a regulator's power compels them: Tesla redacted every robotaxi crash narrative until May 2026, and the unredacted narratives revealed the teleoperated crashes \cite{techcrunch2026teleop,electrek2026unredact}; Cruise omitted from its federal report that its vehicle had dragged a pedestrian, lost its California permits over withheld footage, and paid a civil penalty and a criminal fine \cite{techcrunch2024cruise,doj2024cruise}.

\paragraph{Public law brings gatekeepers and routes; industry writes the mandates.} Comparing source types within each tier locates the two kinds of binding. Public-law documents require gatekeeper approval far more often than industry documents (39 of 61 against 11 of 74; odds ratio 6.4 stratified by tier, $p < .001$) and open a route for affected third parties far more often (21 of 61 against 5 of 74; odds ratio 5.5, $p < .001$). Per-act mandates run the other way (6 of 61 against 20 of 74; odds ratio 0.38, $p = .07$). Names themselves stay cheap: Porkbun registers ANS names for free while experimental, with caps of ten agents per domain \cite{porkbunguide,porkbunkb}, and a revoked name can be registered again as a new registration \cite{porkbunapi}. Cost appears at the gates. Cloudflare keeps a global allowlist and removes services that breach its policy \cite{cfverified}, Mastercard and Visa admit only registered agents \cite{mcagentpay,lohe2025commerce}, drone operators need certificates and flight approvals \cite{mlitlevel4,faa108}, and a vehicle permit decides where a driverless car may drive \cite{cadmvavim}. Rescorla and Barnes warn that identity-based schemes let sites discriminate precisely against specific bots, including public-interest ones \cite{rescorla2026aba}.

\emph{Answer to RQ2.} Industry binds the act where a party holds a claim that needs the record, the cardholder through the chargeback and the operator through booking fees and indemnities, and that party determines whom the record serves. Public law writes the gates and the routes for affected people and records the act for the regulator, so a person who complains under public law holds a route and lacks the record.

\subsection{RQ3: What remains unbound}
\label{sec:rq3}

\paragraph{The model and the control mode.} The model behind a software agent is recorded in none of the 44 industry documents for software agents (95\% upper bound 6.8\%). The one software document that requires it is a state law on high-risk decisions, which requires developers to document the system \cite{coloradoai}. Nine identity documents make the version part of the name, and the registrant chooses the version: ANS v2 creates a new version when the agent card changes, and a model swap behind an unchanged card goes undetected \cite{ansv2}. A2A's Agent Card keeps internals opaque by design \cite{a2aspec}; OpenA2A offers a self-declared model-type field and excludes it from security decisions \cite{fane2026aip}; the OpenID Foundation recommends model and version metadata in an agent's identity and requires none \cite{openidagentic}; and one authorization framework trusts the agent implementation while treating the language model that derives its operations as untrusted \cite{liu2026integration}. The omission has measurable consequences: a leading ID proposal identifies agents only by authentication because their models change \cite{khoja2026aaf}, and audits of model APIs show served models diverging from what users are told \cite{gao2025equality,cai2025substitution}. Robot documents name the model in nine cases, as a property of a product or a dataset: model cards and reports name their models and versions \cite{nvidiagroot,gemini2025robotics}, dataset formats record the software version \cite{lerobotv3}, and EU product law treats software as a product and requires a software bill of materials \cite{pld2024,eucra}. The robot stack composes models per act, with an embodied-reasoning model that plans and calls tools and a vision-language-action model that turns each step into motor commands \cite{gemini2025robotics}, and one research system records, per episode, whether teleoperation, a scripted policy, or a learned policy acted \cite{autort2024}. Eight vehicle documents record the driving software, all through regulators (Section~\ref{sec:rq2}).

The control mode at the moment of an act is recorded in 10 of 135 documents: three payment documents distinguish purchases with the human present from delegated purchases with the human absent \cite{ap2spec,parikh2025ap2,fourez2026vi}, six vehicle documents record engagement or remote intervention \cite{eu2022adsta,afgbv,shenzhenicv,nhtsasgo,nhtsacruise,teslafrip}, and one robot research system records the collection policy \cite{autort2024}. Robot rules regulate control and leave the mode unrecorded: delivery-robot laws require an operator able to monitor and remotely control a device \cite{nvpdd,wvpdd} or a remote override \cite{wehopdd}, Korea's act defines an outdoor mobile robot as one driven autonomously or by remote control \cite{korearobots}, and Japan's guideline asks for the location from which a delivery robot is remotely operated \cite{aichiremote}. Consumer protection laws regulate disclosure in the same way: companion-chatbot and chatbot-disclosure laws require telling a person that they face an AI, and leave unrecorded whether a human directed a given message \cite{casb243,nyart47,maineai,utahai}. A consumer humanoid lets a remote operator take over through a virtual-reality headset when its model cannot complete a task \cite{engadget2025neo,onexneo}, and an automated attack jailbroke three robots controlled by language models into harmful actions \cite{robey2024jailbreak}; in both, the question after an incident is who or what held control.

\paragraph{Succession.} Succession rules split by tier: 1 software document, 12 robot documents, and 1 vehicle document state one. The only software rule appears in ANS v2: when a domain changes hands, the former holder's registrations remain active until they expire or are revoked, and the new holder starts with a fresh reputation \cite{ansv2}. Robot rules come from product, data, and registration law. Whoever substantially modifies a machine becomes its manufacturer \cite{eumachinery,pld2024,eucra}, the Data Act sets rules for when the ownership or use of a connected product changes \cite{eudataact}, and a drone's registration ends when ownership transfers or thirty days after the holder's death \cite{faa48}. Robot law thus tracks who changed the machine and who holds it. The vehicle rule is a prohibition: an exempted robotaxi maker may not sell or transfer title to its exempt vehicles \cite{zooxexempt}, and privately owned driverless cars leave transfer to the purchase contract (Section~\ref{sec:paths}).

\paragraph{Credit.} Because the model is outside every industry software record, an operator can swap models, combine several providers' models, or route each request differently while the name and its log stay constant, and the remaining layers converge on the name holder. OpenAI's terms assign output to the customer as between the parties \cite{openaiterms}, while Meta's Llama license requires a visible attribution notice \cite{llama33}; a party that places its name on a high-risk system becomes its provider \cite{euaiact}; and copyright protects AI-assisted work where a human controlled its expressive elements, a rule the Supreme Court left in place in 2026 \cite{copyright2025,thaler2025}. The law family assigns blame the same way. California bars a defendant who developed, modified, or used AI from arguing that the AI caused the harm autonomously \cite{caab316}, Utah denies a supplier the defense that generative AI undertook the violating act \cite{utahai}, and the UNCITRAL model law attributes an automated system's actions, including unexpected ones, to the person who uses it \cite{uncitral2024}. Each rule names who answers and records no act. Users declare authorship of text they feel little ownership over \cite{draxler2024ghostwriter}, and generative AI yields less credit for good outputs and undiminished blame for harmful ones \cite{porsdammann2023credit}. A verified name aligns the legal and contractual layers on its holder and leaves the provenance that credit depends on outside the record.

\paragraph{The people an act reaches.} Routes for affected third parties come from public law in every tier: 21 of 61 public-law documents open one, against 5 of 74 industry documents. In software, the routes are private actions, appeals, and explanations \cite{casb243,coloradoai,koreaaibasic,maineai}; in robots, public complaint links, incident reports to a city, compulsory insurance, and court-ordered disclosure \cite{wehopdd,korearobots,pld2024}; in vehicles, compulsory insurance, complaint routes for passengers and the public, and claims against manufacturers \cite{kyhb7,ukaps,shenzhenicv}. Industry routes serve parties to the transaction; the IETF gap analysis names the missing party, data concerning a person distinct from the resource owner \cite{chen2026gap}. Contextual integrity locates the harm in flows that breach their context's norms \cite{nissenbaum2004ci}, and language models disclose private information where people would withhold it \cite{mireshghallah2024secret}. Commerce shows the same absence one step removed: mandates certify that a user approved a cart and leave the assembly of the cart unrecorded, while shopping agents concentrate demand and respond to sellers' optimization of descriptions \cite{allouah2025buying,aggarwal2024geo}.

\emph{Answer to RQ3.} The model behind a software agent, the control mode at the moment of an act, and succession outside robot product law remain unbound. Liability rules for AI name who answers and record no act, so credit and blame converge on the name. The people an act reaches gain routes where public law writes the rules.

\subsection{RQ4: As stakes rise, public law takes over the record}
\label{sec:rq4}

\paragraph{Who writes the documents.} The share of documents written by public law rises with physical stakes, from 11 of 55 for software agents to 20 of 40 for robots and 30 of 40 for vehicles (Figure~\ref{fig:recede}), and the measures that public law carries rise with it. Gatekeeper approval rises from 8 of 55 to 17 of 40 and 25 of 40 (permutation $p < .001$; trend $r = .42$), and the rise holds within public law alone (1 of 11, 14 of 20, 24 of 30; $p < .001$), where it survives the random reassignment of 10\% of codes in 99\% of simulated corpora (Figure~\ref{fig:robust}b). Recorded models or driving software rise from 1 of 55 to 9 of 40 and 8 of 40 ($p = .005$). The end user is named as principal in 27 of 55, 14 of 40, and 9 of 40 documents ($p = .032$; $r = -.23$). Within each source type this decline weakens and loses significance (industry: 24 of 44, 6 of 20, 5 of 10; public law: 3 of 11, 8 of 20, 4 of 30), which locates its cause: as a machine gains the power to injure bystanders outside any agreement, the documents that govern it are increasingly written by regulators, who name operators, manufacturers, and permit holders. The person who instructed the machine stays in the operator's own terms.

\paragraph{Who answers.} Of the 80 robot and vehicle documents, 42 name no party that answers for harm (Figure~\ref{fig:answers}). Where a party is named, the source decides which. Private terms place harm on the user in 9 of the 10 that name a party: a humanoid's maker caps its liability at the deposit \cite{onexterms}, a home robot's terms cap it at fifty dollars \cite{astroterms}, a quadruped maker's sale terms rest on mutual indemnity and caps \cite{spottcs}, and robotaxi riders indemnify the operator \cite{waymotos}. Public law places harm on businesses, manufacturers, and insurers in 21 of 27: drone and delivery-robot rules make the operator or permit holder answer \cite{faa108,wehopdd,nvpdd}; Korea requires operators of certified outdoor robots to insure \cite{korearobots}; product law makes manufacturers jointly and severally liable \cite{pld2024}; California directs notices of noncompliance to the manufacturer \cite{cadmvavim}; and the United Kingdom shifts responsibility for how a vehicle drives from its user to an authorized self-driving entity \cite{ukav2024}. Six public-law documents place harm on the user or owner, and they are the instructive exceptions: Texas directs citations to the owner or the holder of a state authorization \cite{texas2025sb2807}, Kentucky and Mississippi treat the owner as operator for insurance \cite{kyhb7,msfave}, a UN regulation keeps responsibility with the driver of an assisted car \cite{unr171}, and Chinese drone rules make the flight organizer answer \cite{chinadrone,shanghaidrone}. The difference between private and public sources is large (9 of 10 against 6 of 27; Fisher's exact $p < .001$). Courts meanwhile allocate fault under shared control case by case: in 2025 a federal jury found a driver 67\% and Tesla 33\% responsible for a fatal crash with Autopilot engaged \cite{benavides2025}, and after the first pedestrian death involving a self-driving test vehicle, the backup driver pleaded guilty while prosecutors declined to charge the company \cite{npr2023uber}, the configuration that the moral crumple zone describes \cite{elish2019crumple}.

\emph{Answer to RQ4.} As stakes rise, public law writes more of the documents, and it brings gatekeepers, software records, and routes for injured people while naming operators instead of the person who instructed the machine. Half of all robot and vehicle documents name no one who answers. Private terms move harm toward the user and public law moves it toward businesses, so the party who answers depends on which document governs the act.

%=====================================================================
\section{Action Paths: Identity Infrastructure Applied}
\label{sec:paths}
%=====================================================================

Table~\ref{tab:paths} traces four acts through the coded components. The first is an AI matchmaker introducing two daters. The second is a distilled colleague: an agent built from a person's documents, messages, and working knowledge so that it answers as that person would, deployed to a team under the person's name. The third is a persona that keeps speaking after the platform that runs it is sold. The fourth is a privately owned driverless car on a trip. For each, we state what the coded documents bind today, what changes as identity infrastructure is adopted, and what remains unbound.

\begin{table*}[t]
\caption{Four action paths. ``Today'' reports what the coded documents record; ``With identity infrastructure'' projects the adoption the documents describe; ``Unbound'' lists what no coded document records.}
\label{tab:paths}
\small
\begin{tabularx}{\textwidth}{>{\raggedright\arraybackslash}p{2.0cm} Y Y Y Y}
\toprule
 & Matchmaker introduces two daters & Distilled colleague proposes an idea & Persona continues after a platform sale & Owned driverless car takes a trip \\
\midrule
Anchor case & AI dating assistant describing matches \cite{perez2026bee} & Credit dispute over an AI-assisted proof \cite{axios2026navier} & Court-supervised sale of a companion-AI platform \cite{unite2026characterai} & Purchase agreement for a privately owned Cybercab \cite{electrek2026cybercab,axios2026cybercab} \\
Components & ANS name for the platform; Web Bot Auth for retrieval; OAuth session per user; A2A if daters' agents negotiate & ANS name under the researcher's domain; MCP tools; routing across several providers' models & Platform name and models transferred; ANS registrations tied to the domain & State authorization and citation rules; crash reporting; manufacturer's remote control and operating area \\
Today & Operator identified; each dater's session grant; no per-sentence authorization & Name and version logged; output attributed to the name & Name continues under the buyer; chats move with the assets & Owner holds title and insurance; manufacturer holds driving, remote control, and trip data \\
With identity infrastructure & Introductions carry a verified badge that can lend the platform borrowed authority \cite{anon2026b} & Name concentrates credit and provider duties on the registrant \cite{euaiact}; model swaps leave the log unchanged \cite{ansv2} & New holder re-registers without the former reputation; old registrations speak until they lapse \cite{ansv2} & Citations reach the owner in Texas \cite{texas2025sb2807} and the manufacturer in California \cite{cadmvavim}; crash reports reach the regulator \cite{nhtsasgo} \\
Unbound & Which dater authorized each disclosure; the described dater's view and challenge & Share of the idea from the researcher's materials; models and providers used & Who now decides what the persona says; consent of users whose chats moved & Control mode at each moment; models and versions driving; owner's and victim's access to the trip record \\
Mandate & Disclosure & Authorship & Succession & Physical act \\
\bottomrule
\end{tabularx}
\end{table*}

\paragraph{The matchmaker: authorization split across principals.} A dating assistant holds private conversations with users and describes matches to one another \cite{perez2026bee}. Every introduction is a disclosure decision on behalf of one dater, addressed to another, written by an agent that also serves the platform. Under the coded documents, the platform holds the name and signs requests (Section~\ref{sec:rq1}); each dater holds a session grant at most; and the dater being described holds no route to see or contest the introduction (Section~\ref{sec:rq3}). As the platform adopts a verified name, introductions arrive with a badge that can lend them weight \cite{anon2026b}, and the per-sentence question, \emph{which dater approved this disclosure}, stays unrecorded. If daters' personal agents negotiate with each other over A2A, each request names a client acting for a user or system \cite{a2aspec}, and the multi-principal structure of the introduction remains invisible to both.

\paragraph{The distilled colleague: credit concentrated on the name.} In 2026 a claimed proof concerning the Navier--Stokes equations of fluid dynamics set off a dispute over credit among researchers who had worked with two companies' models and the company whose model produced the announced result; the model provider acknowledged a possible indirect connection to the researchers' tool-assisted work \cite{axios2026navier,tnw2026bubeck}. A distilled colleague reproduces this structure inside a team. A researcher distills her working knowledge into an agent, registers it under her domain, and deploys it to colleagues. The agent routes requests among several providers' models \cite{ong2025routellm,chen2024frugalgpt} and proposes an idea. The name attributes the idea to her, and the version log records which release spoke. As identity infrastructure matures, the name concentrates contractual ownership \cite{openaiterms} and regulatory duties \cite{euaiact} on her, while copyright protection depends on documenting her expressive contribution \cite{copyright2025}. Teammates and model providers hold no record of who contributed what, which is the condition under which credit disputes arise and under which users claim authorship of text they feel little ownership over \cite{draxler2024ghostwriter}.

\paragraph{The persona after a sale: succession without a successor record.} A companion-AI platform entered bankruptcy, and a court-supervised auction transferred its name, applications, and models to a new owner \cite{unite2026characterai}, under a purchase agreement reported to move users' chats without fresh consent \cite{ppc2026characterai}. The characters keep speaking under their names. Under ANS v2, a new domain holder re-registers without the former reputation while existing registrations continue until they lapse \cite{ansv2}; signed outputs remain attributable after an agent goes quiet \cite{porkbunapi}. The design fiction of a mandatory heir \cite{hu2026inheritance} meets a deployed rule in which succession follows property. Users talking to a persona after the sale see the same name; the change of operator, and with it the change in who decides what the persona says, is recorded only in the transfer of assets.

\paragraph{The owned driverless car: title with the owner, the act with the maker.} Tesla's agreement for the privately owned Cybercab, posted in November 2026, allocates each element this paper tracks \cite{electrek2026cybercab,axios2026cybercab}. The owner holds title and pays for insurance and registration. Tesla holds the driving; the operating area, which it may expand, reduce, or relocate at any time; remote access, restriction, and control, including placing the car in a safe state; suspension for unauthorized or unsafe use; the autonomy data, including cabin-camera images retained for 30 days by default; any commercial use; and resale, which requires its written permission on pain of contractual damages of at least \$50{,}000. How liability divides between owner and manufacturer after a crash remains open in the reported terms \cite{axios2026cybercab}, and in Florida the insurance framework for driverless cars combines auto insurance, product liability, and manufacturer self-insurance \cite{liveinsurance2026}. The coded vehicle documents explain the configuration. Only one states a transfer rule, a regulator's ban on selling exempt robotaxis \cite{zooxexempt}, so the purchase contract writes its own; 9 of 40 name the end user as principal, and three state laws make the owner answer through insurance \cite{texas2025sb2807,kyhb7,msfave}, so the owner enters the record through title and insurance; and the records of software and control mode go to regulators (Section~\ref{sec:rq2}), so the owner and a person the car injures reach the trip record through the manufacturer; Texas requires driverless cars to carry a recording device and sets no retention period for its data \cite{liveinsurance2026}. In the vocabulary of this paper, the name and the insurance sit with the owner, the mandate and the record sit with the manufacturer, and succession requires the manufacturer's consent.

Across the four paths, identity infrastructure answers \emph{who operates this machine}. The question the people involved ask, \emph{who authorized this act, on whose behalf, who was in control, and how can I contest it}, has an answer where some party already holds a claim that needs one: the cardholder in payments, the operator in bookings, the regulator in vehicle reporting.

%=====================================================================
\section{Discussion}
\label{sec:discussion}
%=====================================================================

\subsection{Visibility reallocated}

Visibility proposals asked what information about agents should exist \cite{chan2024visibility}; agency-law analysis asked that it serve inclusivity, visibility, and liability \cite{kolt2026governing}. The audit answers \emph{for whom}. Counterparties, gatekeepers, and verifiers gain names, keys, versions, histories, and in payments the user's signed intent. Across tiers the reallocation has a direction: as machines gain the power to injure, public law writes more of the documents, and regulators, insurers, and injured third parties gain approvals, records, and routes, while the principal who instructed the machine stays in the operator's own terms (Section~\ref{sec:rq4}). The model provider, the data sources, the selection behind a recommendation, and the people an agent describes recede. Visibility flows toward parties that already hold dispute rights, a pattern that matches the absence of redress disclosures across foundation model developers \cite{bommasani2023fmti}. This extends findings on algorithmic supply chains, where accountability disperses across modular actors \cite{cobbe2023supply,widder2023dislocated}: identity infrastructure collapses the chain into one name for liability while leaving its links unrecorded for provenance.

\subsection{Dispute rights precede records}
\label{sec:disputes}

If binding follows dispute rights, the order of policy matters. Disclosure rules tell people that an agent is artificial \cite{sb1001,euaiact}, and attribution rules assign an electronic agent's records to the person whose act it was \cite{ueta1999,uncitral2024}. These rules name a responsible party; the described person, the contributor, and the later interlocutor still lack a procedure that would call for a per-act record. Card payments show the other sequence. A statutory dispute right \cite{fcba} and a cap on liability for unauthorized use \cite{tila1643} placed the burden of proving authorization on the institutions holding the records, and the industry built mandates to carry that proof into agentic commerce \cite{ap2spec,fourez2026vi}. Product liability is moving the same way: the revised EU directive lets courts order disclosure of evidence and presume a defect when a producer withholds it \cite{pld2024}, which gives producers of AI systems a reason to keep the logs that would answer a claim. Driverless vehicles show the sequence with a regulator as the disputing party: crash-reporting duties and permit authority compelled records that an operator had redacted or withheld (Section~\ref{sec:rq2}). The coded corpus specifies the condition. Industry documents that give a party a dispute route bind the specific act at four times the odds of those without one, and the party holding the claim decides whom the record serves. Public law opens routes for affected third parties at 5.5 times the odds of industry documents and binds the act less often, because its routes leave the burden of proof with the person who complains. The new liability laws for AI show the same gap between naming and recording: California and Utah bar the defense that an AI acted autonomously \cite{caab316,utahai}, and the UNCITRAL model law attributes an automated system's actions to its user \cite{uncitral2024}, while the record of what the principal authorized stays outside all three.

The same sequence protects two parties at once. For the name holder, a per-act record separates the acts they authorized from acts performed under their name after a compromise, a model failure, or an operator's own initiative. Today the name is the only evidence, and liability lands on its holder by default. The parties to an agent's failure each point elsewhere: model terms assign outputs and responsibility for content to the customer \cite{openaiterms}, customers attribute failures to the model, and with the model outside every software record (Section~\ref{sec:rq3}), both accounts remain unverifiable. For the affected party, the same record identifies who authorized the act that reached them. A right for a described person to contest what an agent disclosed, a right for a contributor to claim credit, and a duty to notify interlocutors of a change of operator would each create the consumer that per-act records currently lack, provided the burden of showing authorization falls on the party that holds the records, as it does for card payments. Identification is the precondition; a dispute right with that burden turns an identified operator into a recorded act.

\subsection{Usage patterns: what each kind of agent needs recorded}

Machines work for people in four broad ways. Each produces a different dispute and therefore calls for a different record.

\emph{Agents that act} buy, book, browse, send email, or change files on a principal's behalf, as shopping agents and workplace coworker agents do. The dispute belongs to the principal: \emph{I did not authorize this}. Payments answer it with mandates that bind one act to a signed approval \cite{ap2spec}, and delegation frameworks narrow scope at each hop \cite{liu2026integration}. Outside payments, an act binds to a session grant at most (Figure~\ref{fig:ladder}): an email sent or a file changed by a coworker agent carries the operator's signature and the user's standing permission, and a disputed act has only that grant as evidence. Even a signed mandate certifies approval of an outcome the agent assembled under influences the user cannot see. Shopping agents concentrate demand and respond to seller-side optimization \cite{allouah2025buying}, so the persuasion that generative engine optimization brought to answers \cite{aggarwal2024geo} now operates before the mandate is signed. Access agents add a third party: the people whose information an agent retrieves stay outside the record \cite{chen2026gap}, and gatekeepers decide which agents may read the web \cite{rescorla2026aba,chan2024visibility}. This class needs the closed mandate extended from purchases to every consequential act.

\emph{Agents that speak} introduce, advise, or represent someone, as the matchmaker does. The dispute belongs to the person spoken about: \emph{who approved saying this about me}. Binding here is weakest and the personal stakes highest. An agent serving several principals discloses one person's information to another with no per-statement record of whose norm governed the flow \cite{nissenbaum2004ci,mireshghallah2024secret}. Language-model agents leak sensitive information in a quarter or more of privacy-sensitive tasks even when instructed to protect it \cite{shao2024privacylens}, and limiting an agent's data to the task at hand defends against attempts to extract the rest \cite{bagdasarian2024airgap}. A verified badge can lend the message borrowed authority \cite{anon2026b}, and an agent that serves both the platform and the user faces the loyalty conflict agency law anticipates \cite{riedl2025law}. This class needs the disclosure mandate (Table~\ref{tab:mandates}), with a copy available to the person described.

\emph{Agents that generate} write, analyze, or prove, producing content whose value or harm surfaces later. The disputes run in both directions: \emph{whose work is this} when the result is valuable, and \emph{whose fault is this} when it causes harm. The name concentrates credit on its holder while sources and models stay unrecorded; the credit--blame asymmetry predicts that blame converges on the same name \cite{porsdammann2023credit}, and the ghostwriter effect predicts that the holder claims authorship regardless of felt ownership \cite{draxler2024ghostwriter}. The Navier--Stokes dispute shows the provenance question arriving exactly when the stakes peak \cite{axios2026navier}. This class needs the authorship mandate: the models and versions invoked and the share drawn from the principal's materials.

\emph{Machines that move} carry, fetch, deliver, and drive, as household robots, delivery robots, and driverless cars do. The dispute belongs to two parties at once: the owner asks \emph{was I in control}, and the person injured asks \emph{who answers}. The coded documents answer the second question through insurers and operators where public law governs and through the user where private terms govern (Figure~\ref{fig:answers}); they record the first for regulators in vehicles and leave it unrecorded for robots outside research systems. Teleoperation adds a hidden principal \cite{engadget2025neo}, and shared control lets blame drift toward the nearest human \cite{awad2020blame,elish2019crumple}. This class needs the physical-act mandate: the instructing principal, the models invoked, and the control mode at each moment, available to the owner and to anyone the act injured.

Succession cuts across all four. When a name changes hands, the acts, statements, and content issued under it continue with a new principal behind them. The digital afterlife industry already treats such voices as assets \cite{ohman2017afterlife}, the platform sale in our third case moved them with the name intact \cite{unite2026characterai}, and griefbot ethics asks for consent and retirement procedures the standards leave open \cite{hollanek2024griefbots,morris2025ghosts}. The succession mandate supplies the record that each class then needs.

\subsection{Multi-model and multi-agent composition}
\label{sec:multimodel}

Agents increasingly route each request to whichever model fits its cost and difficulty \cite{ong2025routellm,chen2024frugalgpt}, aggregate several models' outputs \cite{wang2025moa}, and delegate subtasks to other agents \cite{hammond2025multiagent}. Under the coded documents, the name stays constant while the producing ensemble changes per request (Section~\ref{sec:rq3}), and robots inherit the same composition when a planning model and an action model share each act \cite{gemini2025robotics}. Three consequences follow. First, the problem of many hands \cite{thompson1980hands} acquires a single visible hand: blame and legal duties converge on the name holder, while the contributions of model providers, open-weight licensors \cite{llama33}, and delegated agents remain diffuse. Second, credit becomes unverifiable in both directions: a name holder cannot prove which model contributed what, and a model provider cannot claim a contribution the log never recorded, which is the structure of the Navier--Stokes dispute \cite{axios2026navier}. Third, delegation chains already carry a model for attenuated, per-hop records: one OAuth framework signs each delegation hop and allows scope to narrow and never widen \cite{liu2026integration}, and the IETF gap analysis lists multi-hop delegation among missing standards \cite{chen2026gap}. Extending per-hop records to the models invoked at each hop would give multi-model agents the provenance their names now lack.

\subsection{Mandates for speech and physical acts}

Payments show that binding a specific act to a principal's signed approval works at internet scale. AP2 pairs an open mandate stating the principal's constraints with a closed mandate binding one act to them \cite{ap2spec}, and Verifiable Intent discloses to each party only what its role requires \cite{fourez2026vi,kaushik2026fido}. Table~\ref{tab:mandates} transfers this structure to speech and to physical acts.

\begin{table}[t]
\caption{Mandates modeled on open and closed payment mandates \cite{ap2spec}. The open mandate states what the principal permits in advance; the closed mandate records one act.}
\label{tab:mandates}
\small
\begin{tabularx}{\columnwidth}{p{1.5cm} Y Y}
\toprule
Mandate & Open (set by principal) & Closed (bound to one act) \\
\midrule
Disclosure & Each fact's tier in the principal's words: share now, later, never, unspecified & Facts used in this message, with tier and the principal who set it \\
Authorship & Source materials contributed; models and providers in use & Share drawn from the principal's materials; models and versions invoked \\
Succession & Designated successor; permitted scope after death or transfer & Operator at the time of this message; a change-of-operator label \\
Physical act & Permitted operating area; when remote takeover is allowed & Instructing principal; models and versions invoked; control mode at each moment \\
\bottomrule
\end{tabularx}
\end{table}

A disclosure mandate operationalizes contextual integrity \cite{nissenbaum2004ci} for multi-principal agents: each closed record states whose norm governed each disclosed fact, and a copy can serve as a receipt to the person described. An authorship mandate gives the name holder evidence of human contribution, which copyright requires \cite{copyright2025}, and gives teammates and model providers a basis for credit that the ghostwriter effect otherwise obscures \cite{draxler2024ghostwriter}. A succession mandate makes a change of operator visible to the people who keep talking to a persona \cite{hollanek2024griefbots}. A physical-act mandate records who instructed a robot or vehicle, which models planned and executed the act, and whether a remote human held control, retained for the period in which a dispute can arise and available to the owner and to anyone the act injured. Selective disclosure keeps private source material with the principal.

\subsection{Obligations to attach to the name}

An agent's name is a regulatory hook. Each obligation below builds on a mechanism already present in the coded documents.

\begin{enumerate}
\item \textbf{Model provenance with a change log.} Registration declares the models and providers in use, and a material change writes a log event, extending version events \cite{ansv2} with the component documentation of model cards \cite{mitchell2019modelcards} and provenance audits \cite{longpre2024provenance}.
\item \textbf{Mandates for consequential speech.} Introductions, persona speech, and advice in someone's name carry closed mandates, extending the payment mandate \cite{ap2spec,fourez2026vi} to the speech-heavy task types above and to physical acts.
\item \textbf{A route for affected people.} Each registration lists a contact through which a described or affected person can object, with a duty to respond, implementing inclusivity \cite{kolt2026governing} and contestability \cite{lyons2021contestability,alfrink2023contestable}. This is the dispute right of Section~\ref{sec:disputes}, and it creates the demand that obligations 1 and 2 supply.
\item \textbf{Explicit succession.} Transfer of the anchoring domain or account suspends speech under the name until the successor re-registers and displays the change, building on the reputation reset in ANS v2 \cite{ansv2} and the platform-sale case \cite{unite2026characterai}.
\item \textbf{Proportional identity with an anonymous path.} Identity checks scale with an agent's privileges over money, personal data, and speech in a person's name, following OpenA2A's tiering \cite{fane2026aip}, while vetted anonymous credentials keep public-interest agents able to read the open web \cite{rescorla2026aba}.
\end{enumerate}

%=====================================================================
\section{Limitations and Future Work}
%=====================================================================

\paragraph{Scope of evidence.} The audit reads public commitments in documents dated 2022 to 2026. Registries' internal practices, gatekeepers' approval criteria, live registrations, and the logs that robots and vehicles actually keep form the next layer of evidence; we plan to sample public agent directories and published crash reports to record what operators disclose, including any model declarations. Purposive sampling targets the documents that deployed systems and active jurisdictions rely on, so the corpus describes the governing core of each tier; a random sample of a registry or a legal database would estimate prevalence across the long tail. The time window screens out statutes in force without amendment since 2021, such as several delivery-robot laws, and the released table lists them. The openly-readable rule makes every code checkable and leaves paid standards outside the corpus, among them ISO robot-safety standards and SAE driving-automation documents, which a licensed second audit can add. Several long regulatory texts exceeded the retrieval window; targeted reads covered the provisions the codebook asks about, codes for three EU product laws rest on their recitals, and the released table marks each truncation. Families of about ten documents support contrasts across tiers and source types and give wide intervals within a family. Many software documents are Internet-Drafts that will change, and drafts outside our sample, such as an IETF proposal that composes per-action accountability profiles \cite{mih2026composition}, would extend the audit.

\paragraph{Coding.} One author coded the corpus and applied four cross-tier consistency rules after coding. The rise of gatekeeping survives 10\% random recoding in 99\% of simulated corpora; the decline of the named principal and the dispute-route association are sensitive to coding error (38\% and 31\% at the same level), and five worst-case recodes would erase the pooled association. The released anchors support recoding by a second coder, which we plan for the next round together with inter-rater agreement.

\paragraph{Proposed participant study.} The audit establishes what identity infrastructure records; how people read those records determines whether it delivers accountability. We propose a preregistered online vignette experiment following established vignette methodology \cite{aguinis2014vignette}.

\emph{Design.} A 3 (scenario: matchmaker introduction, distilled colleague's idea, persona message after a sale) $\times$ 4 (label: unlabeled; verified name; verified name with an authorship or disclosure mandate; verified name with a change-of-operator label) between-subjects design. Each vignette presents one agent message and its label, followed by an outcome that is beneficial in one half of trials and harmful in the other, randomized within scenario.

\emph{Measures.} (1) Credit allocation after a beneficial outcome and (2) blame allocation after a harmful one, each as a constant-sum split across the name holder, the model provider, the AI agent, and the platform, reusing the responsibility measures of an ongoing study of blame in AI-mediated communication \cite{anon2026c}; (3) trust in and perceived authenticity of the message \cite{jakesch2019aimc}; (4) perceived consent of the described or represented person; (5) intention to contest; and (6) manipulation checks for label recall. AI literacy and prior use of AI companions serve as covariates.

\emph{Hypotheses.} H1: A verified name raises trust and the credit allocated to the name holder relative to an unlabeled message, as borrowed authority predicts \cite{anon2026b}; a null result would extend to machine speakers the finding that verification badges leave the credibility of news accounts unchanged \cite{edgerly2019bluecheck}. H2: An authorship or disclosure mandate shifts credit toward the model provider and the described principal and reduces the trust increment in H1 \cite{draxler2024ghostwriter}. H3: A change-of-operator label lowers perceived authenticity and perceived consent in the persona scenario \cite{hollanek2024griefbots,morris2025ghosts}. H4: Blame after harm concentrates on the name holder across label conditions, consistent with the credit--blame asymmetry \cite{porsdammann2023credit} and moral crumple zones \cite{elish2019crumple}. An exploratory arm discloses that the message came from several models, testing whether multi-model disclosure diffuses blame as the problem of many hands predicts \cite{thompson1980hands}.

\emph{Sample and analysis.} With 75 participants per cell (N = 900), the study detects label main effects of $f = 0.11$ at 80\% power ($\alpha = .05$) and scenario-specific contrasts of $d = 0.46$. Constant-sum allocations will be analyzed with Dirichlet regression, and trust and authenticity with linear models including scenario-by-label interactions. The study will be submitted for ethics review and preregistered before data collection.

\paragraph{Further directions.} Interviews with registrants and gatekeepers can explain the approval criteria the audit cannot see. A field audit of agents that already carry ANS names can test whether registrants volunteer the provenance that standards leave optional.

%=====================================================================
\section{Conclusion}
%=====================================================================

Machines that act in someone's name are arriving in software, in homes, on sidewalks, in the air, and on roads, and the documents built to govern them bind what some party's claim already demands: operators to domains, registrations, and permits; purchases to the user's signed approval; rides and deliveries to the customer's account; and driving software to the regulator's approval. They leave the model, the control mode at the moment of the act, the contributions behind a name, and the change of operators unbound, and new liability laws for AI name who answers while recording no act. Across three tiers and 135 documents, two regularities organize the evidence. Records follow claims: industry binds the act where a party holds a claim that needs the record, and that party decides whom the record serves, while public law grants routes to complain before it requires the record. And as stakes rise, public law takes over the record: regulators, insurers, and injured people gain gates, logs, and routes, the person who instructed the machine stays in the operator's terms, and half of the documents for robots and vehicles name no one who answers. Payments show the instrument and the order in which it arrived: the dispute right came first, with the burden of proof on the party holding the records, and the per-act record followed. Speech, credit, succession, and physical action need the same mandates, attached to the same names, and the dispute rights that will call those mandates into being, while these documents are still being written.

\bibliographystyle{ACM-Reference-Format}
\bibliography{refs}

\onecolumn
\appendix
\section{Corpus}
\label{app:corpus}

The 135 coded documents, by tier and family. Dates follow the dating rule of Section~3.1; $^\dagger$ marks a date bounded by the launch of the service or project, by the page's content, or by its copyright year. The released table gives the URL, date basis, verbatim anchors, every code, the 28 documents screened out of the time window, and the secondary summary replaced by its official text.

\begin{small}
\setlength{\tabcolsep}{4pt}
\begin{longtable}{@{}p{0.8cm}p{9.2cm}p{5.0cm}p{1.6cm}@{}}
\toprule ID & Document & Issuer & Date \\ \midrule
\endfirsthead
\toprule ID & Document & Issuer & Date \\ \midrule
\endhead
\midrule
\endfoot
\bottomrule
\endlastfoot
\multicolumn{4}{@{}l}{\textit{Software agents: Identity}} \\
S01 & AGNTCY Identity specification (intro) & AGNTCY (Linux Foundation) & 2025$^\dagger$ \\
S02 & ANS v1 Internet-Draft (draft-narajala-ans-00) & DistributedApps.ai, AWS, Intuit, Cisco & 2025-05 \\
S03 & GoDaddy engineering blog: ANS Registry for the Agentic AI Marketplace & GoDaddy (S. Courtney) & 2025-10 \\
S04 & Porkbun guide: Give an AI agent a verifiable name & Porkbun & 2026$^\dagger$ \\
S05 & Porkbun API v3: Agent Naming (ANS) & Porkbun & 2026$^\dagger$ \\
S06 & Porkbun KB: Register your AI agent with ANS & Porkbun & 2026 \\
S07 & GoDaddy ANS developer documentation & GoDaddy & 2026 \\
S08 & GoDaddy ans-registry GitHub repository & agentnameservice (moved from godaddy) & 2026 \\
S09 & ANS v2 Internet-Draft (draft-narajala-courtney-ansv2-02) & GoDaddy, OWASP, DistributedApps.ai, Cisco & 2026-10 \\
S10 & AGNTCY Agent Directory Service Internet-Draft (draft-mp-agntcy-ads-03) & Cisco & 2026-11 \\
S11 & What is Microsoft Entra Agent ID & Microsoft & 2026-11 \\
S12 & Linux Foundation press release: ANS joins LF & Linux Foundation + 11 supporters & 2026-11 \\
\multicolumn{4}{@{}l}{\textit{Software agents: Web access}} \\
S13 & Cloudflare blog: signed agents & Cloudflare & 2025-08 \\
S14 & IETF Web Bot Auth working group charter & IETF & 2025-09 \\
S15 & Cloudflare blog: registry format for bots and agents & Cloudflare & 2025-10 \\
S16 & Cloudflare docs: Web Bot Auth (bot verification reference) & Cloudflare & 2026 \\
S17 & OpenAI: Help ensure cloud browser access to your site & OpenAI & 2026 \\
S18 & Cloudflare Radar directory entry: ChatGPT agent & Cloudflare & 2026 \\
S19 & Web Bot Auth architecture draft (draft-meunier-web-bot-auth-architecture-05) & Cloudflare authors & 2026-03 \\
S20 & HTTP Message Signatures Directory draft (-05) & Cloudflare authors & 2026-03 \\
S21 & Anonymous Bot Authentication draft (draft-rescorla-anonymous-webbotauth-01) & Independent, Cisco & 2026-07 \\
S22 & Cloudflare docs: Verified bots and signed agents & Cloudflare & 2026-11 \\
\multicolumn{4}{@{}l}{\textit{Software agents: Authorization}} \\
S23 & A2A protocol specification & A2A Project (Linux Foundation) & 2025$^\dagger$ \\
S24 & MCP authorization specification 2025-03-26 & Model Context Protocol & 2025-03 \\
S25 & OAuth On-Behalf-Of User Authorization for AI Agents (-01) & WSO2 & 2025-05 \\
S26 & Identity Management for Agentic AI (whitepaper) & OpenID Foundation & 2025-10 \\
S27 & SD Agent: selective disclosure Agent Cards (draft-nandakumar-agent-sd-jwt-02) & Cisco & 2026-02 \\
S28 & AI Agent Authorization Integration Framework (draft-liu-...-00) & Alibaba, Cisco, Okta & 2026-07 \\
S29 & MCP authorization specification 2026-07-28 & Model Context Protocol & 2026-07 \\
S30 & OpenA2A Agent Identity Protocol (draft-fane-opena2a-aip-03) & OpenA2A & 2026-09 \\
S31 & Agent Authorization use cases and gap analysis (draft-chen-...-05) & China Mobile, CNNIC, Huawei & 2026-10 \\
S32 & AAuth: Agentic Authorization OAuth 2.1 Extension (-02) & Bitwave & 2026-11 \\
\multicolumn{4}{@{}l}{\textit{Software agents: Payments}} \\
S33 & AP2 specification v0.2 & Google (Apache 2.0) & 2025$^\dagger$ \\
S34 & Visa Trusted Agent Protocol specifications page & Visa & 2025$^\dagger$ \\
S35 & Visa trusted-agent-protocol GitHub repository & Visa & 2025$^\dagger$ \\
S36 & x402 payments protocol documentation & Coinbase Developer Platform & 2025$^\dagger$ \\
S37 & Mastercard Agent Pay & Mastercard & 2025$^\dagger$ \\
S38 & Google Cloud blog: Announcing AP2 & Google & 2025-09 \\
S39 & Cloudflare blog: Securing agentic commerce with Visa and Mastercard & Cloudflare & 2025-10 \\
S40 & OpenAI: Accept payments (Agentic Commerce) & OpenAI & 2026 \\
S41 & OpenAI: Product feeds (Agentic Commerce) & OpenAI & 2026 \\
S42 & Mastercard: Verifiable Intent & Mastercard & 2026-03 \\
S43 & Stripe docs: Agentic Commerce Protocol & Stripe, OpenAI, Meta & 2026-04 \\
S44 & FIDO Alliance: Trust layer for agentic payments (AP2 + Verifiable Intent) & FIDO Alliance & 2026-05 \\
\multicolumn{4}{@{}l}{\textit{Software agents: Law and policy}} \\
S45 & Colorado SB24-205 Consumer Protections for Artificial Intelligence & Colorado General Assembly & 2024-05 \\
S46 & UNCITRAL Model Law on Automated Contracting & UNCITRAL & 2024-07 \\
S47 & Measures for Labeling of AI-Generated Synthetic Content & Cyberspace Administration of China, MIIT, MPS, NRTA & 2025-03 \\
S48 & Utah Code Title 13 Ch. 77 Generative AI Consumer Disclosures and Enforcement (SB 226, 2025) & Utah Legislature & 2025-05 \\
S49 & Maine Rev. Stat. tit. 10 \S{}1500-DD Required disclosure of use of AI chatbot in trade and commerce (PL 2025, c. 294) & Maine Legislature & 2025-06 \\
S50 & California AB 316 (Ch. 672, Stats. 2025), Civil Code 1714.46: AI defenses & California Legislature & 2025-10 \\
S51 & California SB 243 (Ch. 677, Stats. 2025): companion chatbots & California Legislature & 2025-10 \\
S52 & New York General Business Law Art. 47 Artificial Intelligence Companion Models (\S{}\S{}1700-1704) & New York Legislature & 2025-11 \\
S53 & Framework Act on the Development of AI and the Creation of a Foundation for Trust (Act No. 21311) & Republic of Korea & 2026-01 \\
S54 & Accelerating the Adoption of Software and AI Agent Identity and Authorization (concept paper) & NIST NCCoE & 2026-02 \\
S55 & Model AI Governance Framework for Agentic AI (v1.5) & Infocomm Media Development Authority, Singapore & 2026-06 \\
\multicolumn{4}{@{}l}{\textit{Robots: Makers}} \\
R01 & Amazon Astro Terms of Use & Amazon & 2023-08 \\
R02 & Walker Tienkung Acceptable Use Policy & UBTECH Robotics & 2025$^\dagger$ \\
R03 & Global Privacy Policy (sidewalk delivery robots) & Starship Technologies & 2025-05 \\
R04 & GR00T N1.5 3B model card & NVIDIA & 2025-06 \\
R05 & Gemini Robotics 1.5 announcement & Google DeepMind & 2025-09 \\
R06 & 1X Privacy Policy & 1X Technologies & 2025-10 \\
R07 & 1X NEO Pre-Order Terms & 1X Technologies & 2025-10 \\
R08 & Spot Terms and Conditions of Sale (SpotTCS 1.24) & Boston Dynamics & 2025-12 \\
R09 & NEO Home Robot product page (Expert Mode) & 1X Technologies & 2026 \\
R10 & iRobot Privacy Policy & iRobot & 2026-11 \\
\multicolumn{4}{@{}l}{\textit{Robots: Specifications}} \\
R11 & An Ethical Black Box for Social Robots: a draft Open Standard & Winfield et al. (RoboTIPS) & 2022-05 \\
R12 & RT-2: Vision-Language-Action Models Transfer Web Knowledge to Robotic Control & Google DeepMind & 2023-07 \\
R13 & AutoRT: Embodied Foundation Models for Large Scale Orchestration of Robotic Agents & Google DeepMind & 2024-07 \\
R14 & LeRobotDataset v3.0 & Hugging Face LeRobot & 2025$^\dagger$ \\
R15 & ASIMOV Benchmark v1 (robot constitutions) & Google DeepMind & 2025 \\
R16 & Gemini Robotics: Bringing AI into the Physical World & Google DeepMind & 2025-03 \\
R17 & GR00T N1: An Open Foundation Model for Generalist Humanoid Robots & NVIDIA & 2025-03 \\
R18 & DROID: A Large-Scale In-the-Wild Robot Manipulation Dataset & DROID team & 2025-04 \\
R19 & Open X-Embodiment: Robotic Learning Datasets and RT-X Models & Open X-Embodiment Collaboration & 2025-05 \\
R20 & openpi README (pi0, pi0.5) & Physical Intelligence & 2025-09 \\
\multicolumn{4}{@{}l}{\textit{Robots: Public space}} \\
R21 & West Virginia HB 4675 (2022), Art. 24 personal delivery devices & West Virginia Legislature & 2022-03 \\
R22 & Interim Regulations on Flight Management of Unmanned Aircraft (State Council Order 761) & State Council and Central Military Commission, China & 2023-05 \\
R23 & NRS 484B.787 Personal delivery devices (SB 422, 2023) & Nevada Legislature & 2023-06 \\
R24 & Unmanned Aircraft Registration WebPortal & MLIT Japan & 2025-08 \\
R25 & Normalizing Unmanned Aircraft Systems Beyond Visual Line of Sight Operations (proposed 14 CFR Part 108) & FAA and TSA & 2025-08 \\
R26 & Remote ID in the UK (CAP3172) & UK Civil Aviation Authority & 2025-09 \\
R27 & West Hollywood Municipal Code Ch. 11.50 Autonomous and Semi-Autonomous Personal Delivery Devices (Ord. 25-29) & City of West Hollywood & 2025-12 \\
R28 & How to fly a drone in Shanghai (Interim Measures for Flight Safety of Civil Unmanned Aircraft) & Shanghai Municipal People's Government & 2026-07 \\
R29 & Unmanned Aircraft LEVEL 4 Flight Web Portal & MLIT Japan & 2026-08 \\
R30 & 14 CFR Part 48 Registration and marking for small unmanned aircraft & FAA & 2026-10 \\
\multicolumn{4}{@{}l}{\textit{Robots: Regulation}} \\
R31 & Product Security and Telecommunications Infrastructure Act 2022, Part 1 & UK Parliament & 2022-12 \\
R32 & Guideline on notification of remote-operated small vehicles (Road Traffic Act Act No. 32 of 2022) & Aichi Prefectural Police & 2023-04 \\
R33 & Regulation (EU) 2023/988 General Product Safety Regulation & European Parliament and Council & 2023-05 \\
R34 & Regulation (EU) 2023/1230 on machinery & European Parliament and Council & 2023-06 \\
R35 & Regulation (EU) 2023/2854 (Data Act) & European Parliament and Council & 2023-12 \\
R36 & Delegated Regulation (EU) 2019/945 Annex Part 2 (class C1) as amended by Regulation (EU) 2024/1108 & European Commission (EASA consolidated text) & 2024 \\
R37 & Regulation (EU) 2024/1689 Artificial Intelligence Act & European Parliament and Council & 2024-06 \\
R38 & Directive (EU) 2024/2853 on liability for defective products & European Parliament and Council & 2024-10 \\
R39 & Regulation (EU) 2024/2847 Cyber Resilience Act & European Parliament and Council & 2024-10 \\
R40 & Intelligent Robots Development and Distribution Promotion Act (Act No. 21065) & Republic of Korea & 2025-10 \\
\multicolumn{4}{@{}l}{\textit{Autonomous vehicles: Operators}} \\
V01 & Tesla Robotaxi Rider Privacy Notice & Tesla & 2025$^\dagger$ \\
V02 & FSD (Supervised) Rideshare Terms of Service & Tesla & 2025$^\dagger$ \\
V03 & Robotaxi Rider Rules & Tesla & 2025$^\dagger$ \\
V04 & Waymo Emergency Response Guide and Law Enforcement Interaction Protocol (Texas DPS) & Waymo & 2025-03 \\
V05 & Zoox Rider Manual & Zoox & 2025-09 \\
V06 & Aurora Public Safety Official and First Responder Interaction Plan (Texas DPS) & Aurora & 2026-05 \\
V07 & Zoox First Responder Interaction Plan (Texas DPS) & Zoox & 2026-06 \\
V08 & Tesla Robotaxi First Responder Interaction Plan and Cybercab Emergency Response Guide (Texas DPS) & Tesla & 2026-09 \\
V09 & Waymo Terms of Service & Waymo & 2026-09 \\
V10 & Waymo Privacy Policy & Waymo & 2026-10 \\
\multicolumn{4}{@{}l}{\textit{Autonomous vehicles: U.S. federal}} \\
V11 & Consent Order with Cruise on crash reporting (press release) & NHTSA & 2024-09 \\
V12 & AV STEP Notice of Proposed Rulemaking & NHTSA & 2024-12 \\
V13 & Third Amended Standing General Order 2021-01 (crash reporting) & NHTSA & 2025-04 \\
V14 & DOT Automated Vehicle Framework announcement & U.S. DOT / NHTSA & 2025-04 \\
V15 & Automated Vehicle Exemption Program domestic exemptions letter & NHTSA & 2025-04 \\
V16 & Part 555 exemption process letter & NHTSA & 2025-06 \\
V17 & 49 CFR Part 563 Event Data Recorders & NHTSA & 2026-05 \\
V18 & Withdrawal of AV STEP proposal & NHTSA & 2026-06 \\
V19 & Interim Part 555 Guidance and Enhanced Application Instructions & NHTSA & 2026-07 \\
V20 & Zoox, Inc.: Grant of Application for Temporary Exemption (No. 2026-01) & NHTSA & 2026-07 \\
\multicolumn{4}{@{}l}{\textit{Autonomous vehicles: U.S. state}} \\
V21 & Mississippi Fully Autonomous Vehicle Enabling (MS FAVE) Act of 2023 (HB 1003) & Mississippi Legislature & 2023-03 \\
V22 & Florida Statutes 627.749 (autonomous vehicles; insurance) & Florida Legislature & 2024 \\
V23 & Code of Alabama Title 32 Ch. 9C Automated Driving Systems (Act 2024-453) & Alabama Legislature & 2024 \\
V24 & Kentucky 2024 Acts ch. 176 (HB 7) autonomous vehicles & Kentucky General Assembly & 2024-04 \\
V25 & California AB 1777 (Ting), Chapter 682, Statutes of 2024 & California Legislature & 2024-09 \\
V26 & Texas S.B. 2807 (automated motor vehicles) & Texas Legislature & 2025-06 \\
V27 & Texas Automated Vehicles Regulatory Program & Texas DMV & 2026-02 \\
V28 & California DMV autonomous vehicle regulations announcement & California DMV & 2026-04 \\
V29 & SB 2807 Law Enforcement Information Sheet & Texas DMV & 2026-05 \\
V30 & California DMV AVIM 2026-002 Notice of AV Noncompliance & California DMV & 2026-07 \\
\multicolumn{4}{@{}l}{\textit{Autonomous vehicles: International}} \\
V31 & Regulations of Shenzhen SEZ on the Administration of Intelligent Connected Vehicles (official English translation) & Standing Committee of Shenzhen Municipal People's Congress & 2022-06 \\
V32 & Commission Implementing Regulation (EU) 2022/1426 (ADS type-approval) & European Commission & 2022-08 \\
V33 & Automated Driving (Level 4 permission system) & National Police Agency Japan & 2023$^\dagger$ \\
V34 & UK Automated Vehicles Act 2024, Explanatory Notes overview & UK Parliament & 2024-06 \\
V35 & Beijing Municipal Regulations on Autonomous Vehicles (official text, 7 chapters, 48 articles) & Standing Committee of the Beijing Municipal People's Congress & 2025-04 \\
V36 & UN Regulation No 171 Driver Control Assistance Systems (consolidated) & UNECE / EU Official Journal & 2025-09 \\
V37 & Automated Passenger Services permitting scheme: Government Response & Department for Transport, UK & 2026-04 \\
V38 & Autonomous Vehicles Approval and Operation Ordinance (AFGBV) & Federal Ministry for Digital and Transport, Germany & 2026-05 \\
V39 & UK VCA: ALKS and Listing of Self-Driving Vehicles & UK Vehicle Certification Agency & 2026-05 \\
V40 & UN Regulation No 185 (Automated Driving Systems) & UNECE / EU OJ & 2026-12 \\
\end{longtable}
\end{small}

\end{document}